\documentclass{iopjournal}

\usepackage{cite}
\usepackage{microtype}
\usepackage{ragged2e}
\usepackage{amsmath}
\usepackage{siunitx}

\usepackage{xcolor}

\begin{document}

\articletype{Paper}

\title{Neutron Dark Decay in Rotating Compact Stars}

\author{P.S. Koliogiannis$^{1,*}$\orcid{0000-0001-9326-7481}, M. Vikiaris$^{2,*}$\orcid{0009-0005-8779-4556}, V. Petousis$^3$\orcid{0000-0002-5575-6476}, and Ch.C. Moustakidis$^2$\orcid{0000-0003-3380-5131}}

\affil{$^1$Department of Physics, Faculty of Science, University of Zagreb, Bijeni\v cka cesta 32, 10000, Zagreb, Croatia}

\affil{$^2$Department of Theoretical Physics, Aristotle University of Thessaloniki, 54124 Thessaloniki, Greece}

\affil{$^3$Institute of Experimental and Applied Physics, Czech Technical University, Prague, 110 00, Czechia}

\affil{$^*$Author to whom any correspondence should be addressed.}

\email{pkoliogi@phy.hr and mvikiari@auth.gr}


\begin{abstract}
\justifying
The presence of dark matter in neutron stars may leave observable signatures in their macroscopic properties, yet the extent to which these signatures encode the microscopic properties of the dark sector remains uncertain. Neutron dark decay, originally proposed to explain the neutron lifetime anomaly, provides a natural framework for addressing this question. Assuming chemical equilibrium between neutrons and self-interacting dark fermions, with the dark component phenomenologically suppressed above a cutoff density, we construct uniformly rotating neutron stars in general relativity up to the Kepler limit and follow their spin-down along sequences of constant baryon mass. The dark admixture at intermediate densities substantially reduces the radii of low- and intermediate-mass stars, improving agreement with recent observational constraints, while leaving the maximum mass nearly unchanged. Remarkably, the stellar radius decreases almost linearly with the fraction of the total baryon number carried by dark fermions, largely independently of the cutoff density and interaction strength. The cutoff density primarily determines the onset of a purely baryonic core, which shifts towards higher stellar masses with increasing rotation, particularly near the Kepler limit. In the limit of fast chemical equilibration, spin-down converts a substantial fraction of the dark fermions back into neutrons, potentially restoring a purely baryonic core. These findings suggest that radius measurements may constrain the dark-matter content of neutron stars despite the degeneracy in the underlying microscopic parameters, while spin-down may provide a mechanism for its progressive depletion.
\end{abstract}

\justifying

\section{Introduction}
\label{sec:intro}
The precise determination of the free neutron lifetime remains an outstanding problem in nuclear physics, with implications extending
from tests of the Standard Model to the physics of the early Universe. Despite considerable experimental progress, a persistent discrepancy
exists between measurements based on neutron disappearance and those based on the detection of its decay products. In bottle experiments,
ultracold neutrons are confined in material or magnetic traps, and their lifetime is inferred from the number of surviving neutrons, yielding
an average of $\tau_n=878.4\pm0.5$~s~\cite{Serebrov-2005,Pichlmaier-2010,Steyerl-2012,Arzumanov-2015,Gonzalez-2021,Fornal-2023}. In contrast, conventional beam experiments determine the lifetime through the detection of protons produced in neutron $\beta$ decay, giving $\tau_n=888.1\pm2.0$~s~\cite{Byrne-1990,Yue-2013}.
The discrepancy of more than $4\sigma$, commonly referred to as the neutron lifetime anomaly, has motivated investigations into the
possible existence of decay channels beyond the Standard Model, although its origin remains unresolved.

An intriguing interpretation of the neutron lifetime anomaly was proposed by Fornal and Grinstein~\cite{Fornal-2018,Fornal-2023}, who
suggested that the neutron may possess an additional decay channel involving particles belonging to the dark sector. Since bottle
experiments are sensitive to the total decay width, whereas proton-counting beam experiments probe the partial width associated
with $\beta$ decay, a branching ratio of approximately $1\%$ into dark final states would account for the observed discrepancy. The available
parameter space for such processes is, however, tightly constrained by nuclear stability. In particular, for a decay into a dark fermion
$\chi$ and a massless companion particle, the stability of $^9$Be, together with the requirement that $\chi$ be stable against
$\beta$ decay, restricts the dark-fermion mass to the narrow interval $937.900~{\rm MeV}<m_{\chi} c^{2}<938.783~{\rm MeV}$~\cite{Fornal-2018}, with the lower bound later raised to $937.993~{\rm MeV}$ by an updated analysis of the stability of $^9$Be~\cite{Fornal-2023}.
While dedicated experimental searches have placed stringent constraints on decay channels involving photons or electron--positron
pairs~\cite{Tang-2018,Sun-2018}, the possibility of a decay into entirely dark final states remains of particular interest. In the
present work, we consider the channel $n\rightarrow\chi+\phi$, where $\phi$ denotes a very light dark boson.

Beyond its implications for the neutron lifetime anomaly, neutron dark decay provides an intrinsic mechanism for the production of dark
matter (DM) in neutron stars. The possibility that a fraction of the neutrons in their interiors may be converted into dark fermions has
attracted considerable attention in recent years, establishing neutron stars as sensitive probes of the properties and interactions of the
dark sector. Following the first studies of its effect on neutron-star structure~\cite{Baym-2018,McKeen-2018,Motta-2018a,Motta-2018b,Grinstein-2019}, the decay has been examined in terms of its particle-physics interpretation and laboratory signatures~\cite{Cline-2018,Tan-2019,Ejiri-2019,Ivanov-2019,Fornal-2020,Strumia-2022,Darini-2023}, and its consequences have been explored for the equation of state (EoS), composition, and global properties of neutron stars~\cite{Husain-2022a,Husain-2023,Gil-2024,Vikiaris-2024,Das-Burgio-2025,Vikiaris-2025,Divaris-2026}, as well as for their oscillation modes and transport properties~\cite{Shirke-2023,Shirke-2024,Husain-2025,Harris-2025}. For a decay rate comparable to that required to explain the lifetime anomaly, the characteristic conversion time scale is of the order of $10^5$~s, considerably shorter than the typical ages of neutron stars, motivating a description in terms of chemical equilibrium between neutrons and dark fermions~\cite{Baym-2018}, even though this estimate refers to the decay in vacuum and the rates in dense matter may differ substantially. The appearance of an additional fermionic degree of freedom, however, can lead to a
substantial softening of the EoS of dense matter. Indeed, early investigations demonstrated that, in the absence of
dark-fermion interactions, the maximum gravitational mass is reduced to approximately $0.7\,M_\odot$~\cite{Baym-2018,McKeen-2018,Motta-2018a},
in clear disagreement with the existence of pulsars with masses around $2\,M_\odot$~\cite{Antoniadis-2013,Cromartie-2020}.
This tension can be alleviated through sufficiently strong repulsive self-interactions among dark fermions~\cite{Baym-2018,McKeen-2018}
or repulsive interactions between neutrons and dark fermions~\cite{Grinstein-2019}. For recent reviews of DM in compact
stars, we refer the reader to Refs.~\cite{Zhou-2023,Gardner-2023,Bramante-2024,Grippa-2025}.

An important uncertainty in extrapolating neutron dark decay to the interiors of neutron stars concerns its behaviour in the strongly
interacting nuclear medium. At densities several times the nuclear saturation density, modifications of the single-particle energies and
effective interactions may alter both the kinematic conditions and the rates of the processes governing the conversion between neutrons
and dark fermions. In the absence of a microscopic description of these effects over the relevant density range, the extent to which
the dark component can populate the innermost regions of neutron stars remains largely uncertain. Of particular interest is the
possibility that the conditions favouring the presence of dark fermions at intermediate densities may cease to be fulfilled at
higher densities. Several physical mechanisms may account for such a suppression. First, the emergence of additional degrees of freedom, such as kaons, hyperons, or deconfined quarks, may modify the chemical equilibrium conditions, thereby limiting or even preventing the production of dark particles. Second, a strong density dependence of the repulsive interaction among dark particles may render their production energetically unfavourable at supranuclear densities. Third, the onset of neutron superfluidity may reduce the rate of dark decay in the relevant density regime, which would limit the further accumulation of DM particles rather than remove those already present. A systematic investigation of these mechanisms is required to establish whether such suppression occurs and to quantify its magnitude and density dependence. Such a density dependence would allow the dark component to modify the EoS predominantly over the density range
that governs the radii of low- and intermediate-mass neutron stars, while preserving the stiffness of matter at higher densities
required to support massive configurations.

This possibility is particularly relevant in light of recent astrophysical inferences of neutron-star masses and radii. The
analysis of the central compact object in the supernova remnant HESS~J1731$-$347 suggests a remarkably low gravitational mass of
$M=0.77^{+0.20}_{-0.17}\,M_\odot$, accompanied by a radius of $R=10.4^{+0.86}_{-0.78}$~km~\cite{HESS-2023}. More recently,
pulse-profile modelling of the millisecond pulsar PSR~J0614$-$3329, employing observations from the Neutron star Interior Composition Explorer (NICER) and XMM-Newton, yielded an equatorial radius of $R_{\rm eq}=10.29^{+1.01}_{-0.86}$~km for a
mass of $M=1.44^{+0.06}_{-0.07}\,M_\odot$~\cite{Mauviard_2025}. For comparison, the analysis of PSR~J0437$-$4715 favours an
equatorial radius of $R_{\rm eq}=11.36^{+0.95}_{-0.63}$~km at a comparable mass of $M=1.42\,M_\odot$~\cite{Choudhury_2024}, while
a radius of $R_{\rm eq}=12.6\pm0.3$~km has been inferred for PSR~J1231$-$1411 at $M=1.04\,M_\odot$~\cite{Salmi-2024}. An even more compact configuration has
been suggested for the accreting millisecond pulsar XTE~J1814$-$338, with an inferred radius of approximately $7$~km
at $M\simeq1.2\,M_\odot$~\cite{Baglio-2013,Kini-2024}. Although these inferences are subject to different observational
and modelling uncertainties, the possibility of relatively small radii at low and intermediate masses, together with the well-established
existence of massive neutron stars, places important constraints on the density dependence of the EoS. Reconciling these properties
generally favours relatively soft matter at intermediate densities, followed by a sufficiently rapid increase in pressure at higher
densities. A variety of microscopic scenarios have been explored in this context, including purely nucleonic
models~\cite{Kubis-2023,Gao-2024}, kaon condensation~\cite{Veselsky-2025a,Veselsky-2025b}, hybrid and strange quark stars~\cite{Li-2023,Brodie-2023,Sedrakian-2023,Mariani-2024,Li-2024,Laskos-2024}, bosonic and mirror-matter configurations~\cite{Pitz-2024,Yang-2024}, and DM-admixed neutron
stars~\cite{Sagun-2023,Lopes-2024,Thakur-2025}.

A further dimension to the problem arises from stellar rotation. The millisecond pulsars employed in recent NICER analyses rotate at
frequencies of several hundred hertz, while the fastest known pulsar reaches a spin frequency of $716$~Hz~\cite{doi:10.1126/science.1123430}. Through centrifugal support, rotation modifies the density profile of a neutron star and generally reduces its central density at a given gravitational mass. For a stellar composition that depends sensitively on the local density, these structural changes may have important consequences for both the abundance and the spatial distribution of the various particle species. In particular, if dark fermions are energetically favoured only over a limited density interval, stars of the same gravitational mass may exhibit qualitatively different central compositions depending on their rotation rates. Furthermore, the gradual loss of angular momentum during the secular evolution of an isolated neutron star leads to compression of its interior, potentially driving a redistribution of the dark component and a change in its total abundance, even in the absence of baryon-number loss. The interplay between rotation and neutron dark decay thus raises the possibility that the DM content of a neutron star may evolve substantially throughout its lifetime.

The motivation for the present work is therefore threefold. First, we extend previous investigations of DM production through neutron dark decay from non-rotating to rapidly rotating neutron stars. Second, since spin-down gradually redistributes matter in the stellar interior, mechanisms involving phase transitions or the emergence of new particle species, irrespective of their underlying physical origin, may leave distinctive imprints on the temporal evolution of these compact objects. Third, we investigate how DM is distributed within the interior of neutron stars throughout their rotational evolution. Determining the relative fractions of ordinary matter and DM is of particular importance, as their interplay may leave observable imprints on astrophysical quantities, potentially enabling future observations to reveal, constrain, or even challenge the presence of DM in these compact objects. In any case, extending the investigation of neutron dark decay to rotating neutron stars constitutes a necessary step towards a more comprehensive assessment of this scenario, as it may provide further support for, or alternatively weaken, the underlying hypothesis.

In this work, we investigate the influence of neutron dark decay on the structure, composition, and rotational evolution of neutron stars within a fully relativistic framework. We consider dark fermions in chemical equilibrium with neutrons, accounting for both repulsive dark-fermion self-interactions and repulsive neutron--dark-fermion interactions. To explore the consequences of a possible suppression of the dark component at supranuclear densities, we introduce a phenomenological cutoff density $n_{\rm cut}$, above which matter is assumed to be purely baryonic. We construct equilibrium sequences of uniformly rotating neutron stars extending from the non-rotating limit to the Kepler limit, together with evolutionary sequences of constant baryon mass. As a first approximation, we treat spin-down as a sequence of stationary, uniformly rotating configurations of constant baryon mass, each in full chemical equilibrium between neutrons and dark fermions, rather than through a fully dynamical description, which would require a time-dependent treatment of the chemical equilibration processes. Nevertheless, even within this simplified framework, valuable physical insights can be gained into the interplay between stellar rotation, DM production, and the structural evolution of neutron stars. Particular emphasis is placed on the extent to which macroscopic stellar properties retain information about the underlying dark-sector interactions and on the role of rotation in determining the internal distribution and total abundance of dark fermions. We show that the reduction in the stellar radius exhibits a nearly linear dependence on the fraction of the total baryon number carried by dark fermions, with only a weak sensitivity to the microscopic interaction parameters and the cutoff density. Furthermore, we show that, as long as chemical equilibrium is maintained, stellar spin-down can lead to a substantial depletion of the dark component through the conversion of dark fermions back into neutrons, accompanied, under appropriate conditions, by the formation of a purely baryonic core.

The paper is organised as follows. In Sec.~\ref{sec:theoretical_framework}, we introduce the hadronic and dark-sector models, describe the construction of the EoS of DM-admixed matter, and outline the general relativistic formalism for uniformly rotating neutron stars. Our results are presented and discussed in Sec.~\ref{sec:results}. Finally, we summarise our main findings and conclusions in Sec.~\ref{sec:concl}.

\section{Theoretical framework}
\label{sec:theoretical_framework}

\subsection{Neutron star matter}
\label{subsec:neutron_star_matter}

\subsubsection{Core composition}
\label{subsubsec:core_composition}

In the nucleonic description of a cold, catalysed neutron star, the core consists mainly of neutrons, with smaller fractions of protons and leptons whose abundances are fixed by $\beta$ equilibrium and charge neutrality at each density. While this description is adequate at densities up to and around nuclear saturation, $n_{s}=0.16~{\rm fm^{-3}}$, at higher densities it inherits the uncertainty in the density dependence of the symmetry energy, and additional degrees of freedom may emerge, including heavy baryons and deconfined quark matter, or even more exotic components, such as boson condensates and DM.

In this work, we model the hadronic component of the core as pure neutron matter (PNM), described by the EoS of Akmal, Pandharipande and Ravenhall~\cite{Akmal-1998} (APR), obtained with the Argonne $v_{18}$ two-nucleon and Urbana IX three-nucleon interactions. A comment is in order regarding the omission of protons and leptons. First, the dark decay channel acts on neutrons, so PNM is the most direct setting in which its effect on stellar structure can be isolated. In this setting, the role of the dark-sector parameters is not entangled with the uncertainties of the nuclear symmetry energy. Second, as shown in Ref.~\cite{Divaris-2026}, even for DM-admixed matter in $\beta$ equilibrium, the symmetry energy affects the baryon--DM admixture and the resulting stellar properties only moderately. We therefore expect the qualitative trends identified here to persist when $\beta$ equilibrium is included, with moderate quantitative changes. A treatment including protons and leptons is left for future work.

\subsubsection{Dark sector}
\label{subsubsec:dark_sector}

Within this description, we allow neutrons to convert into dark-sector particles. Following Refs.~\cite{Fornal-2018,Gil-2024,Motta-2018a,Motta-2018b,Shirke-2023,Shirke-2024}, we consider the channel
\begin{equation}
    n \longrightarrow \chi + \phi \,,
    \label{eq:neutron_dark_decay}
\end{equation}
where $\chi$ is a spin-$1/2$ dark fermion with baryon number $1$ and $\phi$ is a light dark boson. The masses of the decay products are restricted by kinematics and by nuclear stability. Their combined rest energy must lie below that of the neutron for the decay to proceed, while the stability of $^{9}\mathrm{Be}$ against the corresponding dark
decay sets a lower bound. Together, these requirements give~\cite{Fornal-2023,Gil-2024}
\begin{equation}
    937.993~\mathrm{MeV} < (m_\chi + m_\phi)c^2 < 939.565~\mathrm{MeV} \,.
    \label{eq:dark_decay_mass_window}
\end{equation}
The stability of $^{9}\mathrm{Be}$ also bounds the dark fermion mass on its own, $m_\chi c^2 > 937.993~\mathrm{MeV}$. In addition, both $\chi$ and $\phi$ are stable, and can therefore be DM candidates, provided
that~\cite{Fornal-2023}
\begin{equation}
    |m_\chi - m_\phi|\,c^2 < (m_p + m_e)c^2 = 938.783~\mathrm{MeV} \,.
    \label{eq:dark_stability}
\end{equation}
Following Refs.~\cite{Motta-2018a,Motta-2018b}, we adopt $m_\chi c^2 = 938~\mathrm{MeV}$; all of the above conditions hold for $m_\phi c^2 < 1.565~\mathrm{MeV}$. We assume that the light boson $\phi$ leaves the star promptly and does not contribute to the EoS, so its precise mass does not enter our calculations. The dark fermion $\chi$, by contrast, remains gravitationally bound and contributes to the energy density and pressure of the core.

\subsubsection{Dark-matter equation of state}
\label{subsubsec:dm_eos}

The dark fermions produced by the decay are described as a cold Fermi gas. As discussed in Sec.~\ref{sec:intro}, without interactions between the dark fermions the EoS is too soft to support the observed $2~M_\odot$ stars~\cite{Motta-2018a,McKeen-2018,Baym-2018}. To overcome this limitation, we include a repulsive self-interaction between the dark fermions. Specifically, we consider a Yukawa-type potential mediated by a vector boson of mass $m_V$~\cite{Gil-2024,Shirke-2023,Shirke-2024,Cline-2018,Nelson-2019},
\begin{equation}
    V_{\chi\chi}(r) = \frac{g_\chi^2\,\hbar c}{4\pi r}
    \exp\!\left(-\frac{m_V c^2}{\hbar c}\,r\right),
    \label{eq:yukawa_chichi}
\end{equation}
where $g_\chi$ is a dimensionless coupling constant. 
In the mean-field approximation, this interaction adds a term quadratic in $n_{\chi}$ to the energy density, which becomes
\begin{equation}
    \mathcal{E}_\chi(n_\chi) =
    \frac{(m_\chi c^2)^4}{8\pi^2(\hbar c)^3}
    \left[x\sqrt{1+x^2}\,(1+2x^2) - \ln\!\left(x+\sqrt{1+x^2}\right)\right]
    + \frac{(\hbar c)^3}{2z_\chi^2}\,n_\chi^2 \,,
    \label{eq:dm_energy_density}
\end{equation}
with
\begin{equation}
    x = \frac{\hbar c\,(3\pi^2 n_\chi)^{1/3}}{m_\chi c^2} \,,
    \qquad
    z_\chi = \frac{m_V c^2}{g_\chi} \,.
    \label{eq:x_zchi}
\end{equation}
In Eq.~\eqref{eq:dm_energy_density}, the first term corresponds to the energy density of a free Fermi gas, including the rest-mass contribution, while the second term is the self-interaction between the dark fermions. Furthermore, the parameter $z_{\chi}$, in units of MeV, sets the strength of the repulsion, where larger values correspond to weaker repulsion; the free Fermi gas is recovered for $z_{\chi} \to \infty$. In this work, we consider values in the range [100,500]~MeV, within the limits $z_\chi \approx 10$--$1000~\mathrm{MeV}$, obtained from Refs.~\cite{Burgio-2024,Liu-2024b} (and references therein) by considering the adopted mass value.

In addition, we consider the possible repulsive interaction between neutrons and dark fermions. In this case, a light boson $\tilde{\phi}$ acts as a mediator~\cite{Gil-2024,Grinstein-2019}, and the Yukawa-type interaction reads~\cite{Gil-2024,Grinstein-2019}
\begin{equation}
    V_{\chi n}(r) = \frac{\tilde{g}_\chi g_n\,\hbar c}{4\pi r}
    \exp\!\left(-\frac{m_{\tilde\phi} c^2}{\hbar c}\,r\right),
    \label{eq:yukawa_chin}
\end{equation}
where $\tilde{g}_\chi$ and $g_n$ are the dimensionless couplings to the dark fermion and the neutron, respectively, and $m_{\tilde{\phi}}$ denotes the mass of the light boson. In the mean-field approximation, this interaction contributes
\begin{equation}
    \mathcal{E}_{\rm int}(n_n,n_\chi) = \frac{(\hbar c)^3}{2z_{n\chi}^2}\,n_n n_\chi \,,
    \qquad
    z_{n\chi} = \frac{m_{\tilde\phi}c^2}{\sqrt{|\tilde{g}_\chi g_n|}} \,,
    \label{eq:int_energy_density}
\end{equation}
to the energy density, where $n_n$ is the neutron number density. Similar to $z_\chi$, larger values of $z_{n\chi}$ correspond to a weaker interaction. In this work, we consider values in the range [150,500]~MeV, consistent with Ref.~\cite{Gil-2024}.

\subsubsection{Total equation of state}
\label{subsubsec:total_eos}

The total EoS is the sum of three contributions: PNM, dark fermion matter with repulsive self-interactions, and the repulsive interaction between neutrons and dark fermions:
\begin{equation}
    \mathcal{E}(n_n,n_\chi) = \mathcal{E}_{\rm APR}(n_n) + \mathcal{E}_\chi(n_\chi)
    + \mathcal{E}_{\rm int}(n_n,n_\chi) \,,
    \label{eq:total_energy_density}
\end{equation}
where $\mathcal{E}_{\rm APR}$ is the energy density of PNM, including the neutron rest mass. Because $\chi$ carries unit baryon number, the decay of Eq.~\eqref{eq:neutron_dark_decay} conserves the total baryon number density $n = n_n + n_{\chi}$. At fixed $n$, minimising $\mathcal{E}$ with respect to the composition gives the condition of chemical equilibrium,
\begin{equation}
    \mu_n = \mu_\chi \,,
    \quad
    \text{where}
    \quad
    \mu_n = \frac{\partial\mathcal{E}}{\partial n_n} \,,
    \quad
    \mu_\chi = \frac{\partial\mathcal{E}}{\partial n_\chi} \,.
    \label{eq:chemical_equilibrium}
\end{equation}
The pressure then follows from
\begin{equation}
    P = \sum_{i=n,\chi} n_i\mu_i - \mathcal{E} = n\mu - \mathcal{E} \,, \quad \text{where} \quad \mu = \mu_n = \mu_\chi.
    \label{eq:total_pressure}
\end{equation}

\begin{figure}[t!]
    \centering
    \includegraphics[width=0.98\linewidth]{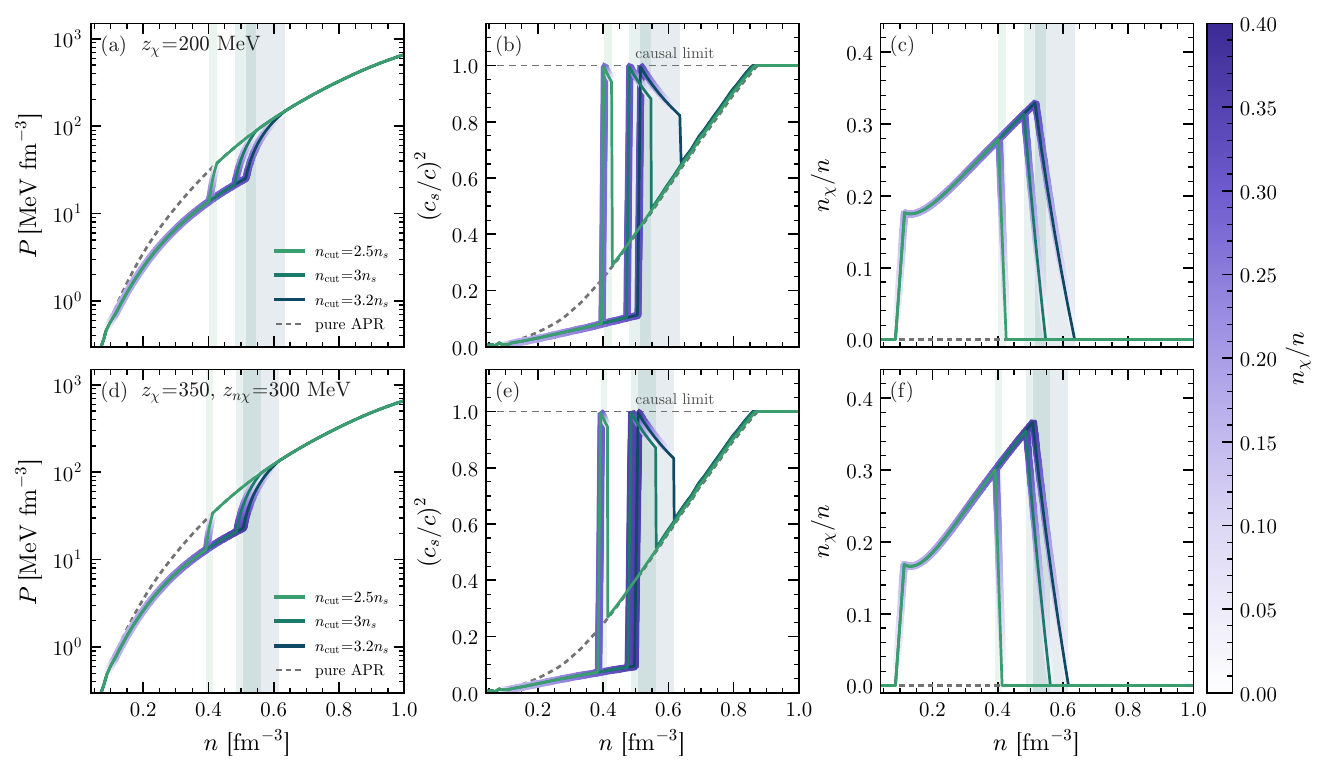}
    \caption{\justifying (a,d) Pressure, (b,e) squared speed of sound, and (c,f) DM fraction as functions of the baryon number density for EoSs with (a--c) $z_{\chi}=200~{\rm MeV}$ and (d--f) $(z_{\chi},z_{n\chi})=(350,300)~{\rm MeV}$, and $n_{\rm cut}=2.5$, 3 and 3.2 $n_s$. The band along each curve denotes the local DM fraction. The shaded vertical bands mark the cutoff transition. The grey dashed line is APR PNM~\cite{Akmal-1998}.}
    \label{fig:eos_cutoff}

    \vspace{0.6cm}
    \includegraphics[width=0.98\linewidth]{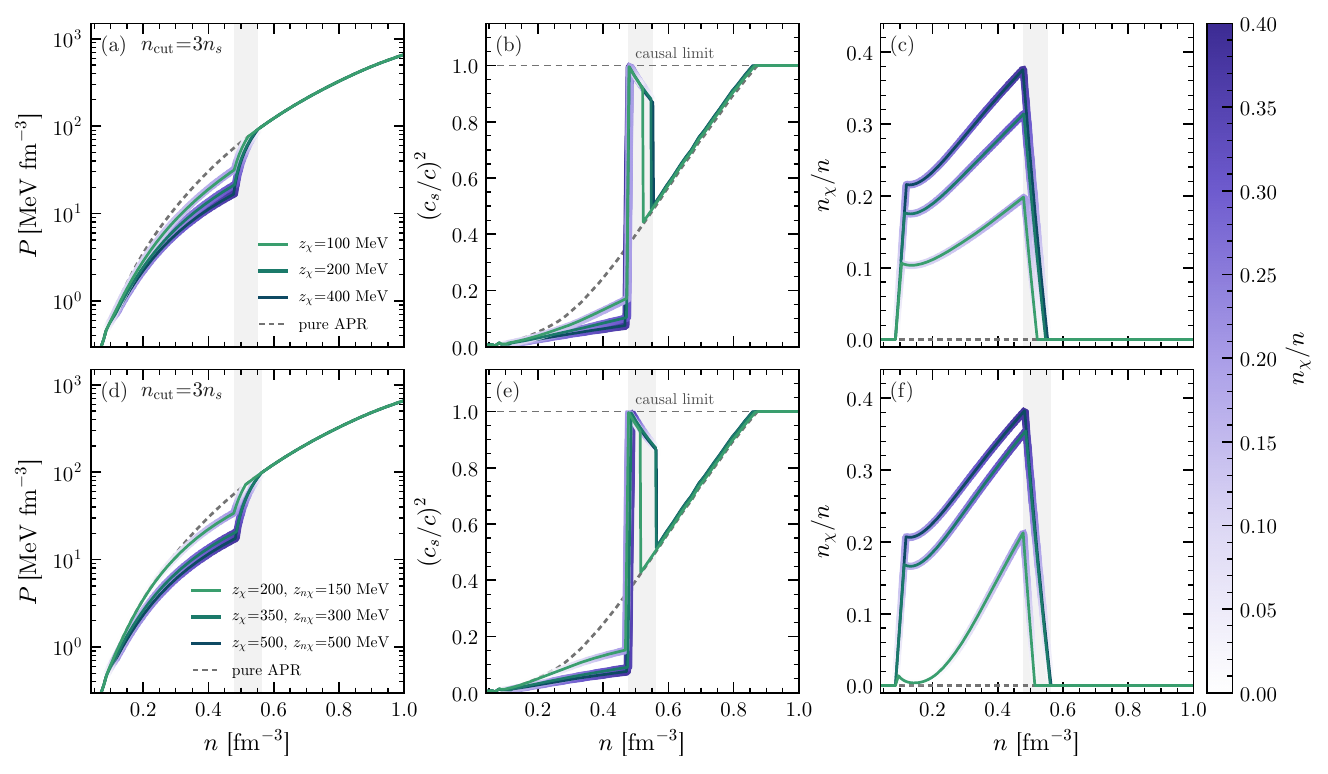}
    \caption{\justifying As Fig.~\ref{fig:eos_cutoff}, for $n_{\rm cut}=3n_s$ and different interactions: (a--c) $z_\chi=100$, 200 and 400 MeV and (d--f) $(z_\chi,z_{n\chi})=(200,150)$, $(350,300)$ and $(500,500)$ MeV.}
    \label{fig:eos_interaction}
\end{figure}

The chemical-equilibrium description is applied up to a cutoff density $n_{\rm cut}$, taken in the range $2$--$3.2\,n_s$, beyond which the dark component is assumed to be suppressed by the mechanisms discussed in Sec.~\ref{sec:intro}. This assumption is phenomenological and does not follow from Eq.~\eqref{eq:total_energy_density}. Above $n_{\rm cut}$, the EoS is matched to PNM using the thermodynamically consistent method of Ref.~\cite{Margaritis-2021}, over the interval $n_1<n<n_2$ with $n_1\simeq n_{\rm cut}$. Across this interval, the pressure increases linearly with $n$, with $n_2$ chosen such that $(c_s/c)^{2}\simeq1$ at $n_1$, while $n_\chi$ decreases linearly and vanishes at $n_2$. The composition is thus prescribed in the matching region, where Eq.~\eqref{eq:chemical_equilibrium} no longer applies. Above $n_2$, the pressure is that of APR, whereas the continuity of the chemical potential lowers the energy per baryon. In this way, the dark admixture is confined to intermediate densities in the star.

Figures~\ref{fig:eos_cutoff} and~\ref{fig:eos_interaction} show the pressure, the squared speed of sound, and the DM fraction as functions of the baryon density, varying the cutoff density and the interaction, respectively, to isolate the effect of each. In both cases, the EoS softens with the increase of $n_\chi$. In particular, a higher cutoff extends the DM-admixed region to higher densities, so $n_\chi$ reaches larger values before the matching region and the softening spans a wider density range. A similar effect follows from increasing $z_\chi$, which weakens the repulsion between the dark fermions. As a direct consequence of the matching, the speed of sound rises in all cases close to the causal limit at the onset of the transition and decreases gradually across it. At still higher densities, where APR itself becomes acausal, the EoS is replaced by the maximally stiff one, with $(c_s/c)^2=1$.

For the crust, we adopt the EoS of Feynman, Metropolis, and Teller~\cite{Feynman-1949} and of Baym, Pethick, and Sutherland~\cite{Baym-1971}, matched to the core EoS at the crust--core interface, $n = 0.08~\mathrm{fm^{-3}}$. Since the dark component appears only above this interface, the crust contains no DM and is identical in all models.

\subsection{Rotating neutron stars}
\label{subsec:rotation}

We consider stationary, axisymmetric, and uniformly rotating configurations of cold matter, in which neutrons and dark fermions form a single perfect fluid and co-rotate at a common angular velocity $\Omega$. This description corresponds to the limit of strong dynamical coupling between the two components, which chemical equilibrium alone does not guarantee, particularly in the absence of a direct neutron--DM interaction. It nevertheless offers a natural starting point for assessing the effects of rotation, complementary to two-fluid treatments in which the components may rotate at different rates~\cite{Cronin-2023,Konstantinou-2024}. In units with $G = c = 1$, the spacetime is described by the metric~\cite{Komatsu-1989,Cook-1994}
\begin{equation}
    ds^2 = -e^{\gamma+\rho}\,dt^2 + e^{2\alpha}\left(dr^2 + r^2 d\theta^2\right)
    + e^{\gamma-\rho}\,r^2\sin^2\theta\,\left(d\phi - \omega\,dt\right)^2 ,
    \label{eq:metric}
\end{equation}
where the potentials $\gamma$, $\rho$, $\alpha$, and $\omega$ depend only on $r$ and $\theta$. The matter is described by the stress--energy tensor
\begin{equation}
    T^{\mu\nu} = (\mathcal{E} + P)\,u^\mu u^\nu + P\,g^{\mu\nu} ,
    \label{eq:stress_energy}
\end{equation}
where $u^\mu = u^t(1,0,0,\Omega)$ is the four-velocity of the fluid, with
\begin{equation}
    u^t = \frac{e^{-(\gamma+\rho)/2}}{\sqrt{1-v^2}} ,
    \qquad
    v = (\Omega - \omega)\, r \sin\theta\, e^{-\rho} ,
    \label{eq:four_velocity}
\end{equation}
and $v$ is the fluid velocity measured by a zero-angular-momentum observer. For uniform rotation and a barotropic EoS, the equation of hydrostatic equilibrium has the first integral
\begin{equation}
    \frac{h}{u^t} = \mathrm{const} ,
    \qquad
    h = \frac{\mathcal{E} + P}{n} = \mu ,
    \label{eq:hydro_equilibrium}
\end{equation}
where $\mu=d\mathcal{E}/dn$ is the baryon chemical potential. The redshifted chemical potential $\mu/u^t$ is therefore uniform throughout the star. Wherever the two species are in chemical equilibrium, $\mu_n = \mu_\chi = \mu$, and this single condition governs both of them; in the matching region, where the composition is prescribed, it applies to $\mu$ alone.

The equilibrium configurations are computed with the RNS code~\cite{Stergioulas-1995}, with the EoS of Sec.~\ref{subsec:neutron_star_matter} as input, where the number density is the total baryon density $n = n_n + n_\chi$. For each configuration we obtain the gravitational mass $M$, the baryon mass $M_0 = m_B N_B$, where $m_B$ is the baryon rest mass, the equatorial radius $R_e$, and the angular momentum $J$. $N_B$ counts both neutrons and dark fermions and is therefore conserved when they interconvert. We characterise the DM content of each star by the ratio $N_\chi/N_B$, where
\begin{equation}
    N_B = \int n\,u^t \sqrt{-g}\;d^3x ,
    \qquad
    N_\chi = \int Y_\chi(n)\,n\,u^t \sqrt{-g}\;d^3x ,
    \label{eq:particle_numbers}
\end{equation}
$Y_\chi = n_\chi/n$ is the DM fraction, and $\sqrt{-g} = e^{2\alpha+\gamma}\,r^2\sin\theta$.

We compute sequences of stars from the static limit up to the Kepler frequency $\Omega_K$, at which the star begins to shed mass, together with sequences of constant $M_0$, which describe the spin-down of an isolated star. Along the latter, the composition is assumed to adjust to the local density at every stage, so that the local DM fraction follows $Y_\chi(n)$ as the star contracts. These sequences therefore represent the limiting case in which the conversion between neutrons and dark fermions is fast compared with the spin-down.

Whether this limit is realised in nature depends on the underlying reaction rates. Since the boson $\phi$ escapes from the star, dark fermions cannot return to neutrons through the inverse of Eq.~\eqref{eq:neutron_dark_decay}, while the channel $\chi\rightarrow n+\phi$ is kinematically forbidden in vacuum. In dense matter, however, the modification of the single-particle energies and interaction-assisted processes, such as $\chi+n\rightarrow n+n+\phi$, may render the conversion possible. A microscopic calculation of the corresponding rates is beyond the scope of the present study, and our results for the spin-down should accordingly be understood as the equilibrium limit of the actual evolution.

\section{Results and discussion}
\label{sec:results}

\begin{figure}[t!]
    \centering
    \includegraphics[width=0.98\linewidth]{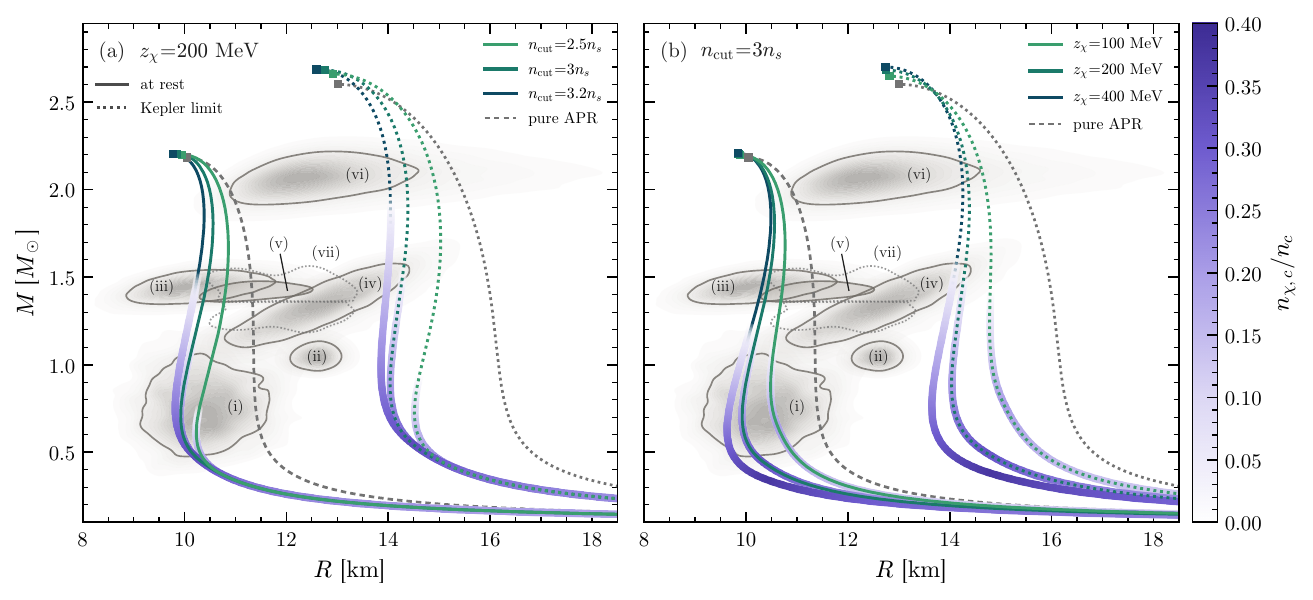}
    \caption{\justifying Gravitational mass as a function of the equatorial radius for (a) $z_{\chi}=200$ MeV and $n_{\rm cut}=2.5$, 3 and 3.2 $n_s$, and (b) $n_{\rm cut}=3n_s$ and $z_\chi=100$, 200 and 400 MeV. Non-rotating stars are denoted with solid lines, while dotted lines mark the Kepler limit; grey lines correspond to APR PNM (dashed for non-rotating stars). The band along each curve denotes the central DM fraction. Squares mark the maximum mass configurations. The contours show the 68\% credible regions of (i) HESS J1731$-$347~\cite{HESS-2023}, (ii) PSR J1231$-$1411~\cite{Salmi-2024}, (iii) PSR J0614$-$3329~\cite{Mauviard_2025}, (iv) PSR J0030+0451~\cite{Miller_2019,Riley_2019,Raaijmakers_2019}, (v) PSR J0437$-$4715~\cite{Choudhury_2024}, and (vi) PSR J0740+6620~\cite{Miller_2021,Riley_2021,Dittmann_2024}, and the dotted contours (vii) the two components of GW170817~\cite{PhysRevLett.119.161101,Abbott_2018,Abbott-2019-X}. The grey shading extends to the 95\% level.}
    \label{fig:mass_radius}
\end{figure}

Figure~\ref{fig:mass_radius} visualises the gravitational mass as a function of the equatorial radius for non-rotating stars and for stars rotating at the Kepler frequency (mass-shedding limit). At a given gravitational mass, the DM component significantly reduces the radius of the star, leading to more compact configurations. This effect is localised at low and intermediate masses, a consequence of the cutoff density. As the mass increases, a growing part of the core lies above $n_{\rm cut}$, where the DM fraction decreases and eventually vanishes. Thus, the DM content $N_\chi/N_B$ of a $2~M_\odot$ star is about half to two-thirds of that of a $1.4~M_\odot$ star. Increasing either the cutoff or the interaction parameters $z_\chi$ and $z_{n\chi}$ (i.e., weakening the repulsion) leads to even more compact configurations. The maximum mass, in contrast, is almost unaffected, exceeding the APR value by at most $1.2\%$ for non-rotating stars and $4\%$ at the Kepler limit (a slight stiffening induced by the matching at $n_2$), so all models remain compatible with the observed $2\,M_\odot$ pulsars~\cite{Antoniadis-2013,Cromartie-2020}. Table~\ref{tab:global} summarises the global properties of all the models considered, while Fig.~\ref{fig:mass_radius} shows a representative subset for clarity.

\begin{table}[t!]
\caption{\justifying Properties of the stars: maximum mass of non-rotating stars ($f=0$) and at the Kepler limit (K), and radius and DM content $N_\chi/N_B$ of non-rotating stars of $1$, $1.4$ and $2~M_\odot$. APR is the EoS without DM. The parameters $z_\chi$ and $z_{n\chi}$ (in MeV) set the DM self-interaction and the neutron--DM interaction, respectively; a dash for $z_{n\chi}$ means that only the DM self-interaction is included.}
\vspace{4pt}
\centering
\begin{tabular}{c c S[table-format=1.1] S[table-format=1.3] S[table-format=1.3] S[table-format=2.2] S[table-format=2.2] S[table-format=2.2] S[table-format=2.1] S[table-format=2.1] S[table-format=2.1]}
\hline
 & & & \multicolumn{2}{c}{$M_{\rm max}$ ($M_\odot$)} & \multicolumn{3}{c}{$R$ (km)} & \multicolumn{3}{c}{$N_\chi/N_B$ (\%)} \\
$z_\chi$ & $z_{n\chi}$ & {$n_{\rm cut}/n_s$} & {$f=0$} & {K} & {$1~M_\odot$} & {$1.4~M_\odot$} & {$2~M_\odot$} & {$1~M_\odot$} & {$1.4~M_\odot$} & {$2~M_\odot$} \\
\hline
\multicolumn{3}{c}{APR} & 2.183 & 2.602 & 11.36 & 11.33 & 10.89 & {--} & {--} & {--} \\[3pt]
 200 & --  & 2.0 & 2.192 & 2.636 & 10.92 & 11.07 & 10.81 &  8.7 &  5.4 &  2.5 \\
 200 & --  & 2.5 & 2.199 & 2.661 & 10.51 & 10.80 & 10.70 & 15.9 & 11.0 &  5.5 \\
 200 & --  & 3.0 & 2.204 & 2.683 & 10.07 & 10.40 & 10.49 & 23.2 & 18.6 & 10.5 \\
 200 & --  & 3.2 & 2.203 & 2.686 & 9.91 & 10.19 & 10.35 & 25.7 & 23.0 & 14.4 \\[3pt]
 350 & 300 & 2.0 & 2.190 & 2.630 & 10.99 & 11.12 & 10.82 &  8.5 &  5.3 &  2.4 \\
 350 & 300 & 2.5 & 2.197 & 2.652 & 10.62 & 10.87 & 10.73 & 15.8 & 10.8 &  5.3 \\
 350 & 300 & 3.0 & 2.203 & 2.679 & 10.07 & 10.37 & 10.47 & 25.6 & 21.1 & 12.1 \\
 350 & 300 & 3.2 & 2.202 & 2.682 & 9.96 & 10.24 & 10.38 & 27.5 & 24.3 & 14.8 \\[3pt]
 100 & --  & 3.0 & 2.196 & 2.648 & 10.51 & 10.70 & 10.62 & 14.4 & 11.6 &  6.3 \\
 400 & --  & 3.0 & 2.209 & 2.701 & 9.89 & 10.28 & 10.44 & 27.5 & 22.0 & 12.6 \\[3pt]
 200 & 150 & 3.0 & 2.188 & 2.621 & 10.88 & 10.93 & 10.71 &  9.9 &  8.9 &  5.0 \\
 500 & 500 & 3.0 & 2.208 & 2.698 & 9.90 & 10.27 & 10.43 & 28.1 & 22.9 & 13.2 \\
\hline
\end{tabular}
\label{tab:global}
\end{table}

The reduced radii obtained here can be compared with the observational constraints shown in Fig.~\ref{fig:mass_radius}. The DM-admixed models in the figure give $R_{1.4}=10.2$--$10.8$~km, a range that includes the radius of about $10.3$~km inferred for PSR J0614$-$3329 at $1.44\,M_\odot$~\cite{Mauviard_2025}. In contrast, the radius of $11.36$~km inferred for PSR J0437$-$4715 at $1.42\,M_\odot$~\cite{Choudhury_2024} essentially coincides with the APR value, and an independent analysis of the NICER data finds even larger radii, $11.9$--$15.5$~km~\cite{Miller_2026}. Since in our description the DM content is fixed by the EoS, each model yields a single mass--radius relation, and two stars of almost equal mass cannot have radii differing by about $1$~km. If both central values were confirmed, this would rather point to a DM content that varies from star to star, as in two-fluid models. Within the current uncertainties, however, the $68\%$ credible regions of PSR J0614$-$3329 and PSR J0437$-$4715 from Refs.~\cite{Mauviard_2025,Choudhury_2024} overlap, and the models with $R_{1.4}\simeq10.8$~km are consistent with both.

At low masses, the constraints are similarly in tension. At $0.77\,M_\odot$, the mass inferred for HESS J1731$-$347~\cite{HESS-2023}, the most compact models reach $9.7$~km, within the $68\%$ credible region of this object, although its distance estimate remains debated. On the other hand, the radius of $12.6$~km inferred for PSR J1231$-$1411 at $1.04\,M_\odot$~\cite{Salmi-2024} lies above both APR ($11.36$~km at $1\,M_\odot$) and the DM-admixed models ($9.9$--$11.0$~km, Table~\ref{tab:global}), although this inference relies on a radius prior restricted to values consistent with earlier constraints. The DM-admixed sequences also fall on the small-radius side of the NICER constraints for PSR J0030$+$0451~\cite{Miller_2019,Riley_2019,Raaijmakers_2019,Vinciguerra_2024} and PSR J0740$+$6620~\cite{Miller_2021,Riley_2021,Dittmann_2024}. Finally, GW170817 constrains the radii of both components to $11.9\pm1.4$~km at the $90\%$ credible level when the EoS is required to support $1.97\,M_\odot$~\cite{Abbott_2018}. This lower bound of about $10.5$~km is satisfied by the less compact models, while the most compact ones lie slightly below it. Overall, the DM admixture provides a mechanism to reduce the radii of low- and intermediate-mass stars, as favoured by PSR J0614$-$3329 and HESS J1731$-$347, while keeping the maximum mass above $2\,M_\odot$, a combination that requires a soft EoS at intermediate densities and a stiff one at high densities.

\begin{figure}[t!]
    \centering
    \includegraphics[width=0.6\linewidth]{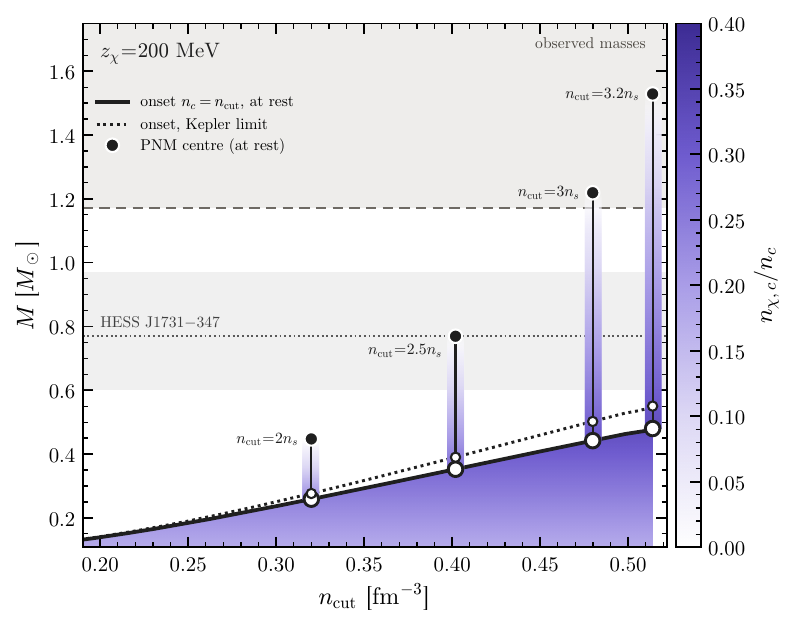}
    \caption{\justifying Gravitational mass of the star whose central density equals the cutoff density, as a function of the cutoff density, for $z_{\chi}=200~{\rm MeV}$. Non-rotating stars are denoted with the solid line, while the dotted line marks the Kepler limit. The colour denotes the central DM fraction. The vertical bars span the cutoff transition of non-rotating stars, from its onset (large open circles) to a PNM centre (filled circles), for $n_{\rm cut}=2$, 2.5, 3 and 3.2 $n_s$; the small open circles mark the onset at the Kepler limit. The horizontal bands mark the range of precisely measured neutron-star masses, $M\geq1.17\,M_\odot$~\cite{Martinez-2015}, and the mass of HESS J1731$-$347~\cite{HESS-2023}.}
    \label{fig:onset_vs_cutoff}
\end{figure}

The composition at the centre of the star is characterised by two masses, listed in Table~\ref{tab:edges} and shown in Fig.~\ref{fig:onset_vs_cutoff} as functions of the cutoff for $z_\chi=200$~MeV: $M_{\rm on}$, at which the central density reaches $n_{\rm cut}$ and the central DM fraction starts to decrease, and $M_{\rm PNM}$, at which it reaches $n_2$ and the centre becomes PNM. Since models with the same interaction share the EoS below their cutoffs, a single mass--central-density sequence gives $M_{\rm on}$ for every cutoff. As $n_{\rm cut}$ increases from $2n_s$ to $3.2n_s$, $M_{\rm on}$ nearly doubles, from $0.26$ to $0.48\,M_\odot$, remaining well below the masses of observed neutron stars, including HESS J1731$-$347. In these models, all observed neutron stars therefore have central densities above $n_{\rm cut}$. Rotation at the Kepler limit raises $M_{\rm on}$ by $7$--$15\%$, and by up to about $20\%$ for the other interactions of Table~\ref{tab:edges}. In contrast, $M_{\rm PNM}$ is far more sensitive to the cutoff, increasing more than threefold over the same range, from $0.45$ to $1.53\,M_\odot$, since the matching region both starts at a higher density and becomes wider, with $n_2-n_{\rm cut}$ growing from $0.008$ to $0.12$~fm$^{-3}$. The cutoff therefore determines whether stars of typical masses have a DM-admixed or a PNM centre. HESS J1731$-$347 illustrates this clearly: at $0.77\,M_\odot$, its centre is already PNM for $n_{\rm cut}=2n_s$ and just reaches PNM for $2.5n_s$, whereas it retains a central DM fraction of $18\%$ for $3n_s$ and $25\%$ for $3.2n_s$, even though its central density exceeds $n_{\rm cut}$ in all four models.

\begin{table}[t!]
\caption{\justifying Transition from DM-admixed matter to PNM at the centre of the star. $n_1$ and $n_2$ (in fm$^{-3}$) delimit the transition in the EoS. $M_{\rm on}$ is the mass of the star with central density $n_1$, where the centre starts to lose its DM, and $M_{\rm PNM}$ the mass of the star with central density $n_2$, above which the centre is PNM, for non-rotating stars ($f=0$), at 716~Hz and at the Kepler limit (K). $f_{\rm K}$ is the Kepler frequency (in Hz) of the star with central density $n_2$; a dash at 716~Hz means $f_{\rm K}<716$~Hz, i.e., every star spinning at 716~Hz has a PNM centre. The coupling parameters $z_\chi$ and $z_{n\chi}$ are in MeV and the masses in $M_\odot$.}
\vspace{4pt}
\centering
\begin{tabular}{c c S[table-format=1.1] S[table-format=1.3] S[table-format=1.3] S[table-format=1.2] S[table-format=1.2] S[table-format=1.2] S[table-format=1.2] S[table-format=1.2] S[table-format=4.0]}
\hline
 & & & & & \multicolumn{2}{c}{$M_{\rm on}$} & \multicolumn{3}{c}{$M_{\rm PNM}$} & \\
$z_\chi$ & $z_{n\chi}$ & {$n_{\rm cut}/n_s$} & {$n_1$} & {$n_2$} & {$f=0$} & {K} & {$f=0$} & {716~Hz} & {K} & {$f_{\rm K}$} \\
\hline
 200 & --  & 2.0 & 0.320 & 0.328 & 0.26 & 0.28 & 0.45 & {--} & 0.52 &  705 \\
 200 & --  & 2.5 & 0.402 & 0.426 & 0.35 & 0.39 & 0.77 & 0.84 & 0.95 & 1024 \\
 200 & --  & 3.0 & 0.480 & 0.547 & 0.44 & 0.50 & 1.22 & 1.28 & 1.57 & 1346 \\
 200 & --  & 3.2 & 0.514 & 0.636 & 0.48 & 0.55 & 1.53 & 1.59 & 1.97 & 1538 \\[3pt]
 350 & 300 & 2.0 & 0.315 & 0.322 & 0.27 & 0.29 & 0.44 & {--} & 0.50 &  675 \\
 350 & 300 & 2.5 & 0.392 & 0.413 & 0.35 & 0.38 & 0.73 & 0.80 & 0.89 &  975 \\
 350 & 300 & 3.0 & 0.486 & 0.561 & 0.44 & 0.50 & 1.27 & 1.34 & 1.63 & 1374 \\
 350 & 300 & 3.2 & 0.507 & 0.617 & 0.46 & 0.52 & 1.46 & 1.53 & 1.88 & 1495 \\[3pt]
 100 & --  & 3.0 & 0.479 & 0.521 & 0.66 & 0.78 & 1.15 & 1.22 & 1.45 & 1233 \\
 400 & --  & 3.0 & 0.477 & 0.553 & 0.34 & 0.38 & 1.24 & 1.30 & 1.61 & 1388 \\[3pt]
 200 & 150 & 3.0 & 0.478 & 0.514 & 0.75 & 0.91 & 1.15 & 1.22 & 1.43 & 1172 \\
 500 & 500 & 3.0 & 0.482 & 0.563 & 0.36 & 0.40 & 1.28 & 1.34 & 1.66 & 1405 \\
\hline
\end{tabular}
\label{tab:edges}
\end{table}

\begin{figure}[t!]
    \centering
    \includegraphics[width=0.98\linewidth]{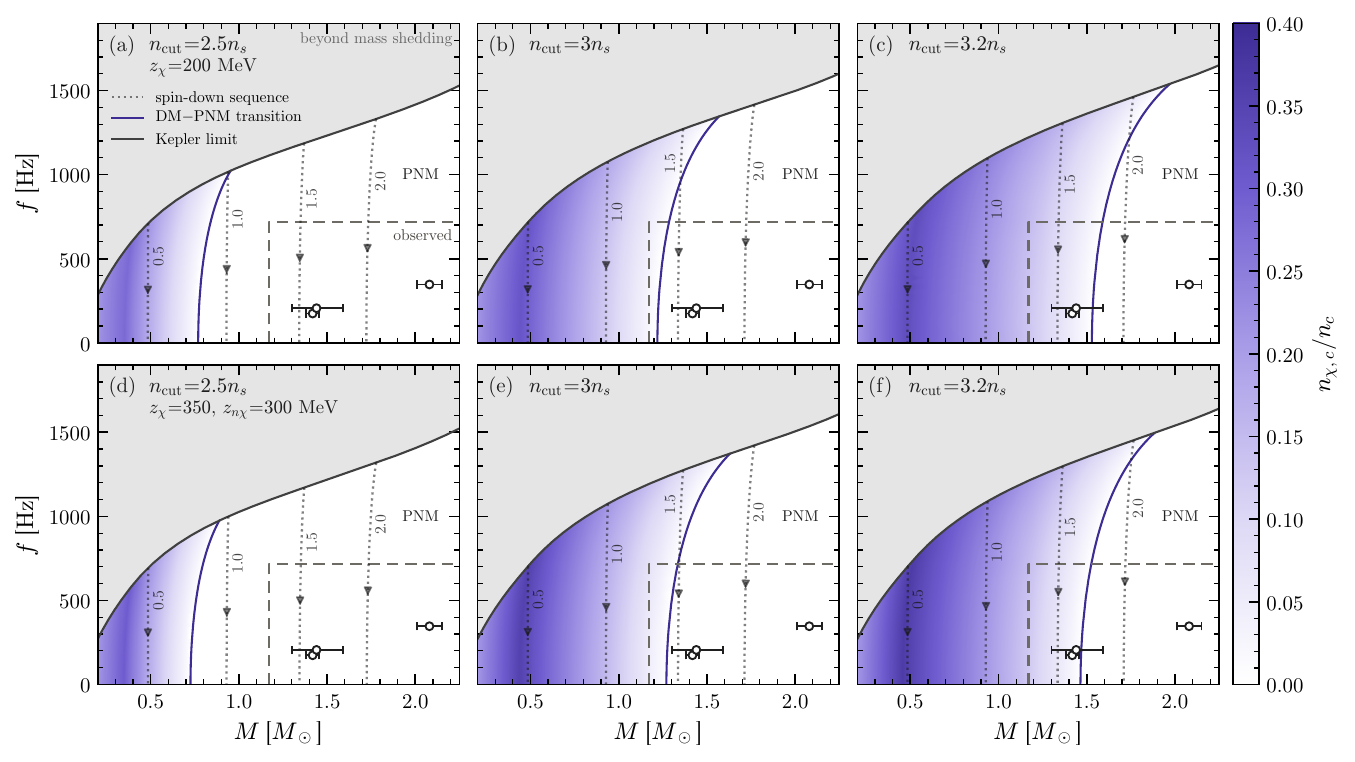}
    \caption{\justifying Central DM fraction of uniformly rotating stars in the mass--frequency plane for (a--c) $z_\chi=200$ MeV and (d--f) $(z_\chi,z_{n\chi})=(350,300)$ MeV, with $n_{\rm cut}=2.5$, 3 and 3.2 $n_s$. The violet line marks the DM--PNM transition at the centre, and the black line the Kepler limit. Dotted lines are spin-down sequences at fixed baryon mass, labelled by $M_0$ in $M_\odot$. The dashed box marks the range of precisely measured neutron-star masses, $M\geq1.17\,M_\odot$~\cite{Martinez-2015}, and of observed spin frequencies, up to 716 Hz~\cite{doi:10.1126/science.1123430}, and the symbols the pulsars with measured mass and spin, in order of increasing mass: PSR J0437$-$4715~\cite{Choudhury_2024}, PSR J0030+0451~\cite{Miller_2019,Riley_2019,Raaijmakers_2019}, and PSR J0740+6620~\cite{Miller_2021,Riley_2021,Dittmann_2024}.}
    \label{fig:edge_mass_spin_cutoff}
\end{figure}

\begin{figure}[t!]
    \centering
    \includegraphics[width=0.98\linewidth]{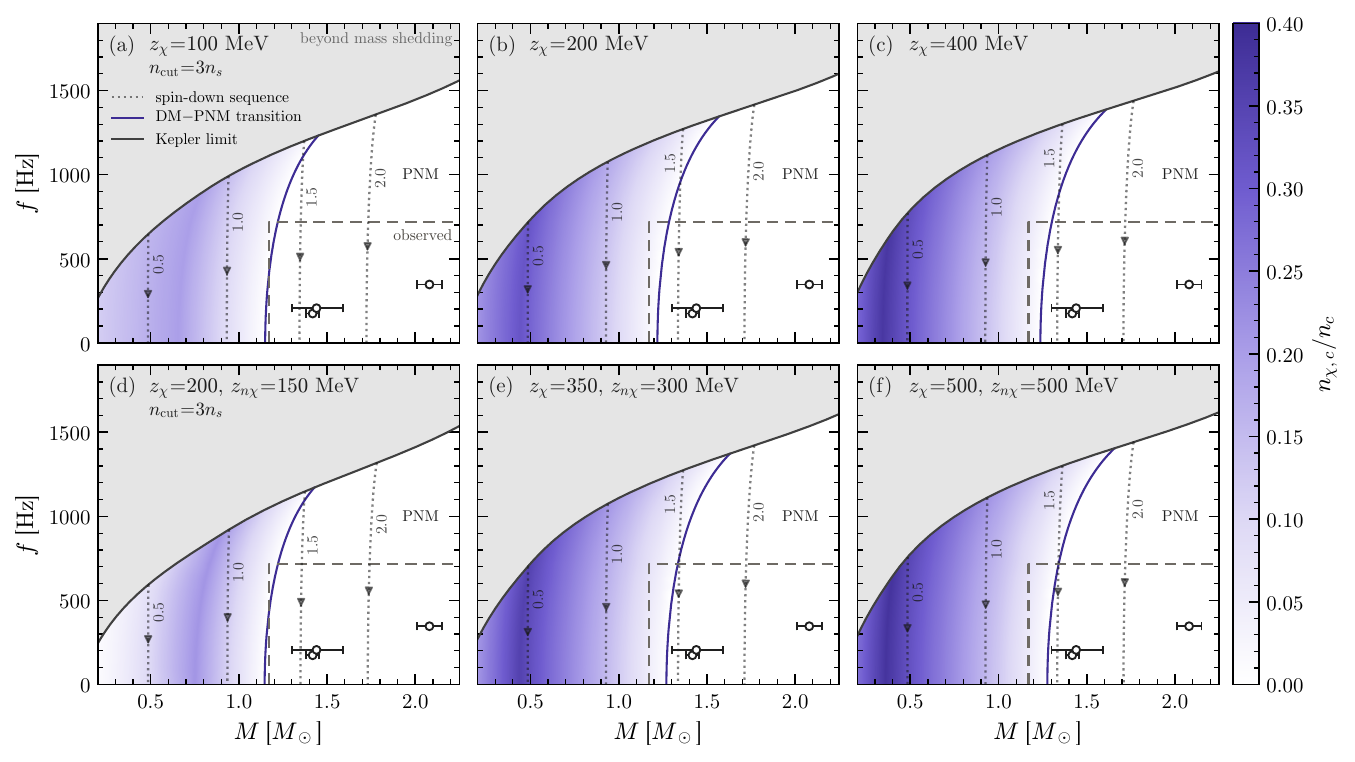}
    \caption{\justifying As Fig.~\ref{fig:edge_mass_spin_cutoff}, for $n_{\rm cut}=3n_s$ and different interactions: (a--c) $z_\chi=100$, 200 and 400 MeV and (d--f) $(z_\chi,z_{n\chi})=(200,150)$, $(350,300)$ and $(500,500)$ MeV.}
    \label{fig:edge_mass_spin_interaction}
\end{figure}

Figures~\ref{fig:edge_mass_spin_cutoff} and~\ref{fig:edge_mass_spin_interaction} extend these boundaries to the mass--frequency plane. Since rotation lowers the central density at fixed gravitational mass, a rotating star must be more massive for its centre to reach $n_2$, and the DM--PNM boundary moves to higher masses with increasing frequency. For the observed spins the shift is small: at $716$~Hz, $M_{\rm PNM}$ increases by $0.06$--$0.08\,M_\odot$ in all models with $n_{\rm cut}\geq2.5n_s$, nearly independently of the cutoff and the interaction. For $n_{\rm cut}=2n_s$, the Kepler frequency of the star with central density $n_2$ lies below $716$~Hz, so every star spinning at $716$~Hz has a PNM centre. Near mass shedding, the shift becomes substantial, reaching $14$--$30\%$ at the Kepler limit and growing with the cutoff. Since $M_{\rm PNM}$ itself grows with the cutoff, the boundary meets the Kepler sequence at higher frequencies for higher cutoffs, from about $700$~Hz for $n_{\rm cut}=2n_s$ to about $1.5$~kHz for $3.2n_s$. Rotation therefore changes the central composition substantially only close to mass shedding, at frequencies above those observed so far.

The higher the cutoff, the larger the part of the observed population with a DM-admixed centre (Fig.~\ref{fig:edge_mass_spin_cutoff}). For $n_{\rm cut}=2.5n_s$, all pulsars shown lie on the PNM side of the boundary, while for $3n_s$ the boundary reaches the low-mass end of the observed range. For $3.2n_s$, PSR J0437$-$4715 and PSR J0030$+$0451, evaluated at their inferred masses and measured spins, retain central DM fractions of about $1$--$5\%$, whereas the more massive PSR J0740$+$6620 has a PNM centre. The constant-$M_0$ sequences show how the central composition evolves during spin-down. As the central density increases, a centre below $n_{\rm cut}$ becomes richer in DM, one between $n_{\rm cut}$ and $n_2$ becomes poorer, and a sequence that crosses $n_2$ develops a PNM core.

At fixed $n_{\rm cut}=3n_s$, the interaction mainly affects $M_{\rm on}$ (Fig.~\ref{fig:edge_mass_spin_interaction}). Increasing $z_\chi$ from $100$ to $400$~MeV raises the equilibrium DM fraction and lowers $M_{\rm on}$ by almost a factor of two. The neutron--DM repulsion acts in the opposite direction: adding $z_{n\chi}=150$~MeV to $z_\chi=200$~MeV raises $M_{\rm on}$ from $0.44$ to $0.75\,M_\odot$. The two interactions are therefore partly degenerate, and the models with $(z_\chi,z_{n\chi})=(350,300)$ and $(500,500)$~MeV give radii within $0.1$~km, DM contents within $3$ percentage points, and values of $M_{\rm on}$ similar to those with $z_\chi=200$ and $400$~MeV alone. In contrast, $M_{\rm PNM}$ varies by only about $10\%$, because $n_2$ spans only $0.51$--$0.56$~fm$^{-3}$. $M_{\rm PNM}$ follows $n_2$, which increases as the repulsion weakens; this also accounts for the differences between the two interactions in Fig.~\ref{fig:edge_mass_spin_cutoff}.

\begin{figure}[t!]
    \centering
    \includegraphics[width=0.98\linewidth]{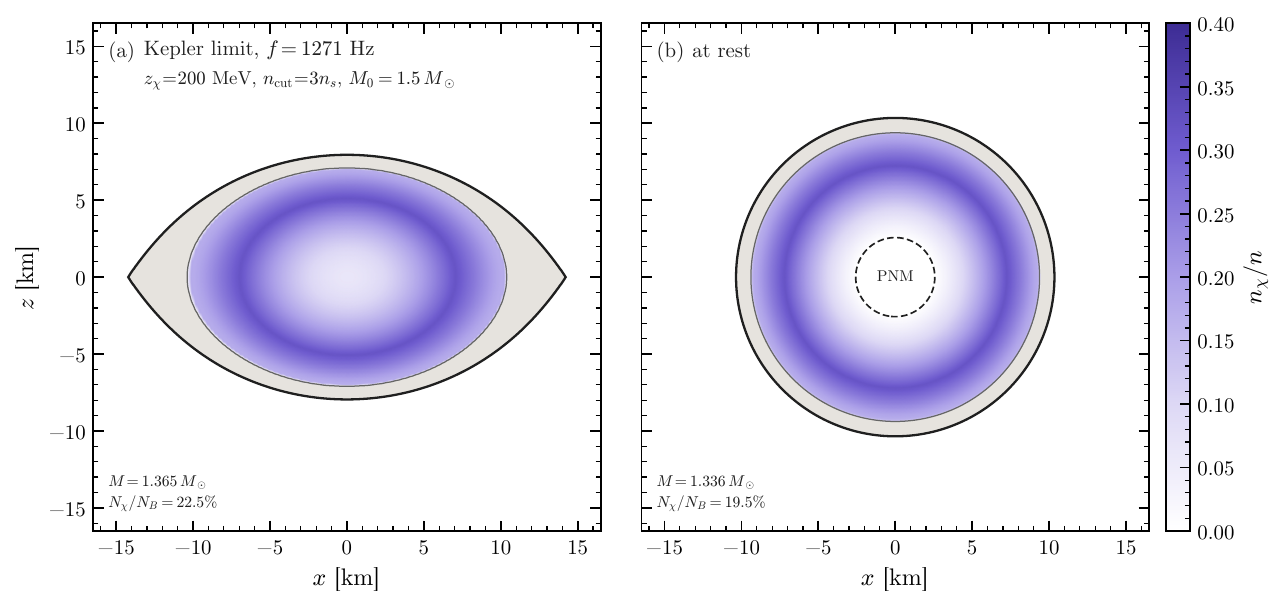}
    \caption{\justifying Meridional cross-section of a star with $M_0=1.5\,M_\odot$ for $z_\chi=200$ MeV and $n_{\rm cut}=3n_s$, (a) at the Kepler limit and (b) at rest. The colour denotes the local DM fraction. The dashed line in (b) encloses the PNM core, and the grey layer contains no DM (the crust and a thin outer-core shell). The rotation axis is vertical.}
    \label{fig:star_cross_section}
\end{figure}

Figure~\ref{fig:star_cross_section} follows the internal composition of a star with $M_0=1.5\,M_\odot$ during spin-down, for $z_\chi=200$~MeV and $n_{\rm cut}=3n_s$. At the Kepler limit, the star rotates at $1271$~Hz, with $M=1.365\,M_\odot$ and $R_e=14.2$~km, and is strongly oblate, with the equatorial cusp characteristic of mass shedding. Its central density, $0.53$~fm$^{-3}$, lies below $n_2$, so the DM-admixed region extends to the centre. As the star spins down and contracts, the central density rises to $0.57$~fm$^{-3}$ and crosses $n_2$. The non-rotating star ($M=1.336\,M_\odot$, $R=10.3$~km) thus has a PNM core, surrounded by a DM-admixed shell that occupies most of the core volume; only a layer less than $0.1$~km thick below the crust, where the density is too low for DM to appear, contains no DM. The formation of the PNM core therefore redistributes the DM radially, while leaving an extended reservoir at intermediate densities.

\begin{figure}[t!]
    \centering
    \includegraphics[width=0.98\linewidth]{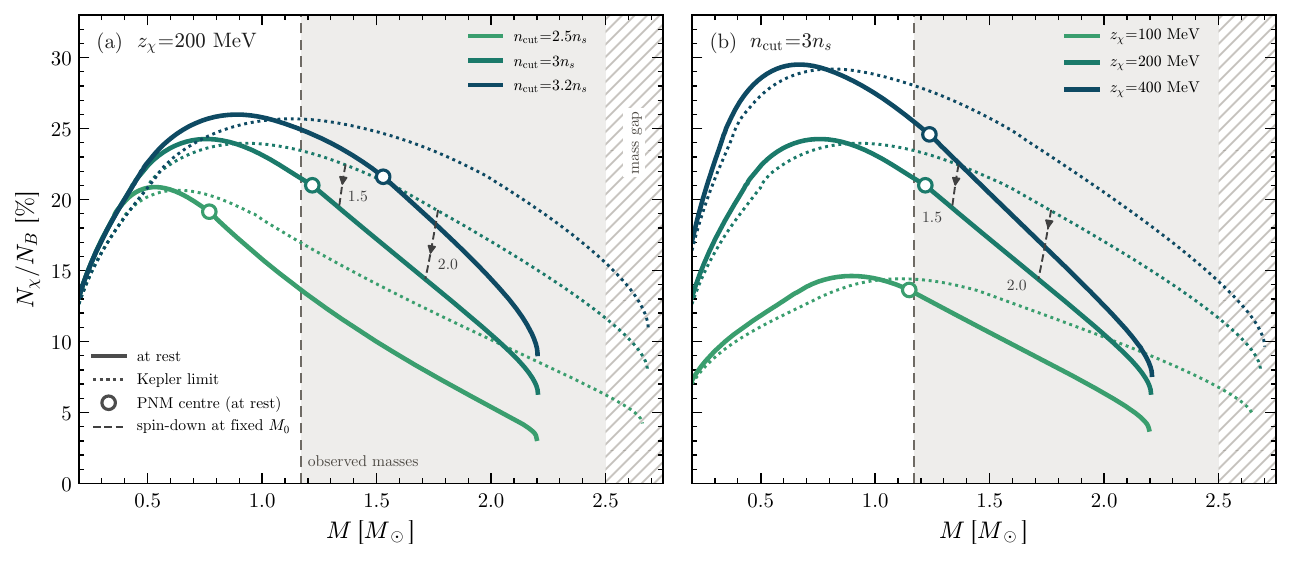}
    \caption{\justifying DM content of the whole star as a function of the gravitational mass for (a) $z_\chi=200$ MeV and $n_{\rm cut}=2.5$, 3 and 3.2 $n_s$, and (b) $n_{\rm cut}=3n_s$ and $z_\chi=100$, 200 and 400 MeV. Non-rotating stars are denoted with solid lines, while dotted lines mark the Kepler limit. Open circles mark the non-rotating star whose centre becomes PNM. Dashed lines follow spin-down sequences at fixed baryon mass, labelled by $M_0$ in $M_\odot$. The shaded region marks the range of precisely measured neutron-star masses, $M\geq1.17\,M_\odot$~\cite{Martinez-2015}, drawn up to the lower edge of the mass gap (hatched region).}
    \label{fig:dm_content}
\end{figure}

The difference between the central and the total composition is quantified in Fig.~\ref{fig:dm_content}, which shows the fraction of the baryon number carried by the dark fermions, $N_\chi/N_B$. Along the non-rotating sequences, $N_\chi/N_B$ rises with mass, peaks at $0.5$--$0.9\,M_\odot$ for the models shown, and then decreases as a growing share of the baryons lies above $n_{\rm cut}$. The decrease is gradual, because the DM-admixed shell persists: for $z_\chi=200$~MeV and $n_{\rm cut}=3n_s$, the centre becomes PNM at $1.22\,M_\odot$, yet the DM still carries $19\%$ of the baryon number at $1.4\,M_\odot$, compared with a peak of about $24\%$. Across the models of Table~\ref{tab:global}, $N_\chi/N_B$ ranges from $9\%$ to $28\%$ at $1\,M_\odot$ and from $5\%$ to $24\%$ at $1.4\,M_\odot$. The neutron--DM repulsion reduces it considerably, more than halving it at both masses for $z_{n\chi}=150$~MeV relative to $z_\chi=200$~MeV alone.

\begin{figure}[t!]
    \centering
    \includegraphics[width=0.98\linewidth]{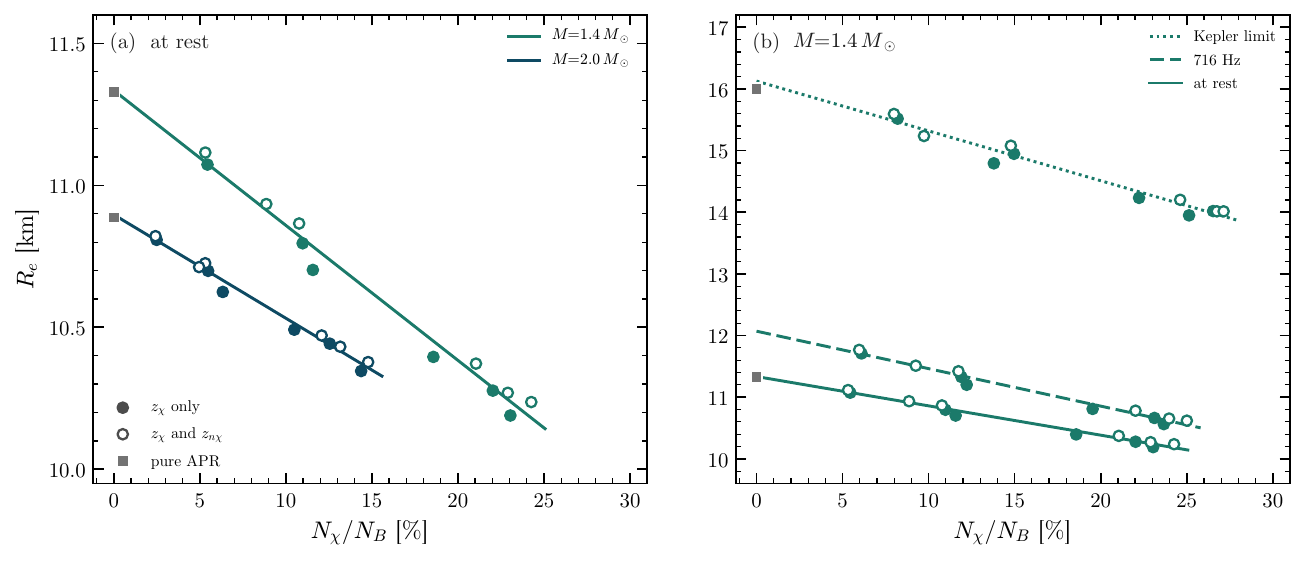}
    \caption{\justifying Equatorial radius as a function of the DM content of the star for all the models of Table~\ref{tab:global}, for (a) non-rotating stars of $1.4$ and $2\,M_\odot$ and (b) stars of $1.4\,M_\odot$ at rest, at $716$~Hz, and at the Kepler limit. Filled circles denote the models with only the DM self-interaction, and open circles those that also include the neutron--DM interaction. The lines are linear fits to the $12$ models; the squares mark pure APR, computed at rest and at the Kepler limit, which is not included in the fits.}
    \label{fig:radius_dm}
\end{figure}

Remarkably, the DM content also determines the radius, as shown in Fig.~\ref{fig:radius_dm}. At fixed mass and rotation, the radii of all $12$ models follow the linear relation
\begin{equation}
    R_e = R_0\left(1 - \eta\,\frac{N_\chi}{N_B}\right) ,
    \label{eq:radius_dm}
\end{equation}
where $R_0$ is the radius extrapolated to vanishing DM content and $\eta$ measures its fractional reduction. For non-rotating stars of $1.4\,M_\odot$, $R_0=11.33$~km and $\eta=0.42$, which corresponds to a reduction of about $0.5$~km per $10$ percentage points of DM content. No model deviates from it by more than $0.1$~km, and although APR is not included in the fit, its radius is recovered in the absence of DM. The radius thus reflects how much of the baryon number is transferred to the dark sector, almost irrespective of the combination of cutoff and interaction that produces it; the main remaining trend is that the models with neutron--DM repulsion lie slightly above the others. Within these models, for instance, the radius of about $10.3$~km inferred for PSR J0614$-$3329 corresponds to $N_\chi/N_B\approx22\%$. A radius measurement can therefore constrain the DM content of a star, but not the individual parameters of the model.

The linear behaviour is not particular to this mass, nor to non-rotating stars. At rest, $\eta$ decreases from $0.48$ at $1\,M_\odot$ to $0.33$ at $2\,M_\odot$, while the deviations remain within about $0.1$~km. For $1.4\,M_\odot$, rotation increases $R_0$ to $12.07$~km at $716$~Hz and $16.13$~km at the Kepler limit, with $\eta\simeq0.50$ in both cases and deviations of up to $0.13$ and $0.22$~km, respectively. The same DM content therefore reduces the equatorial radius more strongly in a rapidly rotating star. Up to $400$~Hz, however, the relation shifts by less than $0.2$~km, so that the non-rotating values remain a good approximation for most observed pulsars. Since all models share the same nuclear EoS, the coefficients are specific to APR, and whether the relation holds more generally remains to be examined with other EoSs.

Rotation increases the DM content at fixed gravitational mass, since it lowers the interior densities, so that less matter lies above $n_{\rm cut}$. For $z_\chi=200$~MeV and $n_{\rm cut}=3n_s$, $N_\chi/N_B$ of the $1.4\,M_\odot$ star rises from $18.6\%$ in the non-rotating case to $22.2\%$ at the Kepler limit, but by only about one percentage point at $716$~Hz. Rotation also brings these stars into the lower mass gap, $M>2.5\,M_\odot$ (hatched region in Fig.~\ref{fig:dm_content}), between the heaviest neutron stars and the lightest black holes, where compact objects have been inferred from GW190814~\cite{Abbott-2020-GW190814} and GW230529~\cite{Abac-2024-GW230529} (see also the latest catalogue and population analysis of compact binary mergers~\cite{LVK-2026-GWTC6,LVK-2026-GWTC6-pop}). While the non-rotating maximum masses remain below $2.21\,M_\odot$, the Kepler sequences reach $2.62$--$2.70\,M_\odot$ (Table~\ref{tab:global}); at $2.5\,M_\odot$, these stars spin at about $1.7$--$1.8$~kHz and retain $N_\chi/N_B\approx3$--$16\%$. In these models, a neutron star in the mass gap therefore requires near-Keplerian rotation, well above the observed spin frequencies, but can still carry an appreciable DM fraction (see also Ref.~\cite{Vikiaris-2025}). Along a spin-down sequence $N_B$ is conserved, so the decrease of $N_\chi/N_B$ directly measures the net conversion of dark fermions into neutrons in the limit of fast equilibration. From the Kepler limit to rest, $N_\chi/N_B$ decreases from $22.5\%$ to $19.5\%$ for $M_0=1.5\,M_\odot$ and from $19.3\%$ to $14.4\%$ for $M_0=2.0\,M_\odot$, so that about $13\%$ and $25\%$ of the initial dark fermions are converted, respectively.

\section{Conclusions}
\label{sec:concl}

In this work, we have investigated the implications of neutron dark decay for the structure, composition, and rotational evolution of neutron stars. Our results demonstrate that the presence of dark fermions over a limited density range can substantially alter the macroscopic properties of neutron stars, leading to more compact configurations at low and intermediate masses while preserving the ability of dense matter to support massive stars. At fixed mass and rotation, the radius decreases almost linearly with the fraction of the baryon number carried by dark fermions, by about $0.5$~km per $10$ percentage points for a non-rotating star of $1.4\,M_\odot$, largely independently of the cutoff density and the interaction strength. A radius measurement may therefore constrain the DM content of a star, whereas different combinations of the underlying microscopic parameters can lead to similar stellar configurations. The density dependence of the dark component plays a decisive role in determining its spatial distribution, allowing for the formation of a PNM core surrounded by an extended region of DM-admixed matter. Rotation further enriches this picture by modifying the density distribution within the star and, consequently, the conditions under which dark fermions populate its interior. In particular, provided that chemical equilibration is fast compared with the spin-down, the progressive compression accompanying the loss of angular momentum can drive the conversion of dark fermions back into neutrons, substantially reducing the total DM content and potentially altering the composition of the stellar core. These findings suggest that the abundance and distribution of DM in neutron stars may evolve considerably over their lifetimes, establishing a close connection between the microscopic properties of the dark sector and the rotational evolution of compact stars.

An important question that emerges from the present study concerns the extent to which the presence of DM in neutron stars can be established through astrophysical observations. Further insight into this problem requires a microscopic understanding of the processes governing neutron dark decay in dense matter, particularly their density dependence and the time scales associated with the establishment of chemical equilibrium. Departures from equilibrium during spin-down may provide an additional source of internal heating, potentially leaving observable signatures in the thermal evolution of neutron stars. Extending the present analysis to $\beta$-equilibrated matter and a broader range of nuclear EoSs would further establish the robustness of our findings against uncertainties in the description of strongly interacting matter. From an observational perspective, increasingly precise measurements of neutron-star masses and radii, complemented by gravitational-wave observations of compact binary mergers, offer promising avenues for probing the influence of DM on stellar structure. In particular, the combined investigation of tidal deformabilities, moments of inertia, and stellar oscillations may help disentangle the contributions of the hadronic and dark sectors, ultimately providing complementary constraints on the properties of DM and its possible role in neutron-star interiors.

\funding{P.S.K. acknowledges the following support. This work was supported by the Croatian Science Foundation under the project number HRZZ-UIP-2026-6884. This work is supported by the Croatian Science Foundation under the project Relativistic Nuclear Many-Body Theory in the Multimessenger Observation Era (HRZZ-IP-2022-10-7773). This paper was supported by the European Union – NextGenerationEU through the National Recovery and Resilience Plan 2021--2026 -- Institutional grant of University of Zagreb Faculty of Science (Nuclear Astrophysics). This research was supported by the European Union – NextGenerationEU through the National Recovery and Resilience Plan 2021–2026 Institutional grants of University of Zagreb Faculty of Science (PMF-PRESTIGE).}

\roles{
\noindent\textbf{P.S. Koliogiannis:} Conceptualization, Methodology, Software, Validation, Formal analysis, Investigation, Resources, Data curation, Writing -- original draft, Writing -- review \& editing, Visualization, Supervision, Project administration, Funding acquisition.

\noindent\textbf{M. Vikiaris:} Methodology, Software, Validation, Formal analysis, Writing -- original draft, Writing -- review \& editing.

\noindent\textbf{V. Petousis:} Writing -- review \& editing.

\noindent\textbf{Ch.C. Moustakidis:} Conceptualization, Writing -- original draft, Writing -- review \& editing, Supervision.}

\data{The data that support the findings of this study are available upon reasonable request from the authors.}

\bibliographystyle{iopart-num-doi}
\bibliography{references}

\providecommand{\newblock}{}
\begin{thebibliography}{10}
\expandafter\ifx\csname url\endcsname\relax
  \def\url#1{{\tt #1}}\fi
\expandafter\ifx\csname urlprefix\endcsname\relax\def\urlprefix{URL }\fi
\providecommand{\eprint}[2][]{\url{#2}}

\bibitem{Serebrov-2005}
Serebrov A, Varlamov V, Kharitonov A {\em et~al.\/} 2005 Measurement of the neutron lifetime using a gravitational trap and a low-temperature {Fomblin} coating \href{https://doi.org/10.1016/j.physletb.2004.11.013}{{\em Phys. Lett. B\/} {\bf 605} 72--78}

\bibitem{Pichlmaier-2010}
Pichlmaier A, Varlamov V, Schreckenbach K and Geltenbort P 2010 Neutron lifetime measurement with the {UCN} trap-in-trap {MAMBO} {II} \href{https://doi.org/10.1016/j.physletb.2010.08.032}{{\em Phys. Lett. B\/} {\bf 693} 221--226}

\bibitem{Steyerl-2012}
Steyerl A, Pendlebury J~M, Kaufman C, Malik S~S and Desai A~M 2012 Quasielastic scattering in the interaction of ultracold neutrons with a liquid wall and application in a reanalysis of the {Mambo I} neutron-lifetime experiment \href{https://doi.org/10.1103/PhysRevC.85.065503}{{\em Phys. Rev. C\/} {\bf 85} 065503}

\bibitem{Arzumanov-2015}
Arzumanov S, Bondarenko L, Chernyavsky S, Geltenbort P, Morozov V, Nesvizhevsky V, Panin Y and Strepetov A 2015 A measurement of the neutron lifetime using the method of storage of ultracold neutrons and detection of inelastically up-scattered neutrons \href{https://doi.org/10.1016/j.physletb.2015.04.021}{{\em Phys. Lett. B\/} {\bf 745} 79--89}

\bibitem{Gonzalez-2021}
Gonzalez F~M, Fries E~M, Cude-Woods C {\em et~al.\/} ($\mathrm{UCN}\ensuremath{\tau}$ Collaboration) 2021 Improved neutron lifetime measurement with {$\mathrm{UCN}\ensuremath{\tau}$} \href{https://doi.org/10.1103/PhysRevLett.127.162501}{{\em Phys. Rev. Lett.\/} {\bf 127} 162501}

\bibitem{Fornal-2023}
Fornal B 2023 Neutron dark decay \href{https://doi.org/10.3390/universe9100449}{{\em Universe\/} {\bf 9} 449}

\bibitem{Byrne-1990}
Byrne J, Dawber P~G, Spain J~A {\em et~al.\/} 1990 Measurement of the neutron lifetime by counting trapped protons \href{https://doi.org/10.1103/PhysRevLett.65.289}{{\em Phys. Rev. Lett.\/} {\bf 65} 289--292}

\bibitem{Yue-2013}
Yue A~T, Dewey M~S, Gilliam D~M, Greene G~L, Laptev A~B, Nico J~S, Snow W~M and Wietfeldt F~E 2013 Improved determination of the neutron lifetime \href{https://doi.org/10.1103/PhysRevLett.111.222501}{{\em Phys. Rev. Lett.\/} {\bf 111} 222501}

\bibitem{Fornal-2018}
Fornal B and Grinstein B 2018 Dark matter interpretation of the neutron decay anomaly \href{https://doi.org/10.1103/PhysRevLett.120.191801}{{\em Phys. Rev. Lett.\/} {\bf 120} 191801}

\bibitem{Tang-2018}
Tang Z, Blatnik M, Broussard L~J {\em et~al.\/} 2018 Search for the neutron decay {$n\to X+\gamma$}, where {$X$} is a dark matter particle \href{https://doi.org/10.1103/PhysRevLett.121.022505}{{\em Phys. Rev. Lett.\/} {\bf 121} 022505}

\bibitem{Sun-2018}
Sun X, Adamek E, Allgeier B {\em et~al.\/} (UCNA Collaboration) 2018 Search for dark matter decay of the free neutron from the {UCNA} experiment: {$n\ensuremath{\rightarrow}\ensuremath{\chi}+{e}^{+}{e}^{\ensuremath{-}}$} \href{https://doi.org/10.1103/PhysRevC.97.052501}{{\em Phys. Rev. C\/} {\bf 97} 052501(R)}

\bibitem{Baym-2018}
Baym G, Beck D~H, Geltenbort P and Shelton J 2018 Testing dark decays of baryons in neutron stars \href{https://doi.org/10.1103/PhysRevLett.121.061801}{{\em Phys. Rev. Lett.\/} {\bf 121} 061801}

\bibitem{McKeen-2018}
McKeen D, Nelson A~E, Reddy S and Zhou D 2018 Neutron stars exclude light dark baryons \href{https://doi.org/10.1103/PhysRevLett.121.061802}{{\em Phys. Rev. Lett.\/} {\bf 121} 061802}

\bibitem{Motta-2018a}
Motta T~F, Guichon P~A~M and Thomas A~W 2018 Neutron to dark matter decay in neutron stars \href{https://doi.org/10.1142/S0217751X18440207}{{\em Int. J. Mod. Phys. A\/} {\bf 33} 1844020}

\bibitem{Motta-2018b}
Motta T~F, Guichon P~A~M and Thomas A~W 2018 Implications of neutron star properties for the existence of light dark matter \href{https://doi.org/10.1088/1361-6471/aab689}{{\em J. Phys. G: Nucl. Part. Phys.\/} {\bf 45} 05LT01}

\bibitem{Grinstein-2019}
Grinstein B, Kouvaris C and Nielsen N~G 2019 Neutron star stability in light of the neutron decay anomaly \href{https://doi.org/10.1103/PhysRevLett.123.091601}{{\em Phys. Rev. Lett.\/} {\bf 123} 091601}

\bibitem{Cline-2018}
Cline J~M and Cornell J~M 2018 Dark decay of the neutron \href{https://doi.org/10.1007/JHEP07(2018)081}{{\em J. High Energy Phys.\/} {\bf 2018} 81}

\bibitem{Tan-2019}
Tan W 2019 Neutron oscillations for solving neutron lifetime and dark matter puzzles \href{https://doi.org/10.1016/j.physletb.2019.134921}{{\em Phys. Lett. B\/} {\bf 797} 134921}

\bibitem{Ejiri-2019}
Ejiri H and Vergados J~D 2019 Neutron disappearance inside the nucleus \href{https://doi.org/10.1088/1361-6471/aaf55b}{{\em J. Phys. G: Nucl. Part. Phys.\/} {\bf 46} 025104}

\bibitem{Ivanov-2019}
Ivanov A, Höllwieser R, Troitskaya N, Wellenzohn M and Berdnikov Y 2019 Neutron dark matter decays and correlation coefficients of neutron {$\beta^-$}-decays \href{https://doi.org/10.1016/j.nuclphysb.2018.11.005}{{\em Nucl. Phys. B\/} {\bf 938} 114--130}

\bibitem{Fornal-2020}
Fornal B and Grinstein B 2020 Neutron’s dark secret \href{https://doi.org/10.1142/S0217732320300190}{{\em Mod. Phys. Lett. A\/} {\bf 35} 2030019}

\bibitem{Strumia-2022}
Strumia A 2022 Dark matter interpretation of the neutron decay anomaly \href{https://doi.org/10.1007/JHEP02(2022)067}{{\em J. High Energy Phys.\/} {\bf 2022} 67}

\bibitem{Darini-2023}
Darini L 2023 Dark matter implications of the neutron anomaly \href{https://doi.org/10.1140/epjc/s10052-023-11497-9}{{\em Eur. Phys. J. C\/} {\bf 83} 364}

\bibitem{Husain-2022a}
Husain W, Motta T~F and Thomas A~W 2022 Consequences of neutron decay inside neutron stars \href{https://doi.org/10.1088/1475-7516/2022/10/028}{{\em J. Cosmol. Astropart. Phys.\/} {\bf 2022} 028}

\bibitem{Husain-2023}
Husain W and Thomas A~W 2023 Novel neutron decay mode inside neutron stars \href{https://doi.org/10.1088/1361-6471/aca1d5}{{\em J. Phys. G: Nucl. Part. Phys.\/} {\bf 50} 015202}

\bibitem{Gil-2024}
Bastero-Gil M, Huertas-Rold{\'a}n T and Santos D 2024 Neutron decay anomaly, neutron stars, and dark matter \href{https://doi.org/10.1103/PhysRevD.110.083003}{{\em Phys. Rev. D\/} {\bf 110} 083003}

\bibitem{Vikiaris-2024}
Vikiaris M, Petousis V, Veselsk{\'y} M and Moustakidis C~C 2024 Supramassive dark objects with neutron star origin \href{https://doi.org/10.1103/PhysRevD.109.123006}{{\em Phys. Rev. D\/} {\bf 109} 123006}

\bibitem{Das-Burgio-2025}
Das H~C and Burgio G~F 2025 Neutron decay anomaly and its effects on neutron star properties \href{https://doi.org/10.3390/universe11050159}{{\em Universe\/} {\bf 11} 159}

\bibitem{Vikiaris-2025}
Vikiaris M, Petousis V, Veselsk{\'y} M and Moustakidis C~C 2025 Neutron star with dark matter admixture: A candidate for bridging the mass gap \href{https://doi.org/10.1142/S0218271825500646}{{\em Int. J. Mod. Phys. D\/} {\bf 34} 2550064}

\bibitem{Divaris-2026}
Divaris M and Moustakidis C~C 2026 Neutron dark decay in neutron stars: The role of the symmetry energy \href{https://doi.org/10.1103/23rn-52bw}{{\em Phys. Rev. C\/} {\bf 113} 055807}

\bibitem{Shirke-2023}
Shirke S, Ghosh S, Chatterjee D, Sagunski L and Schaffner-Bielich J 2023 R-modes as a new probe of dark matter in neutron stars \href{https://doi.org/10.1088/1475-7516/2023/12/008}{{\em J. Cosmol. Astropart. Phys.\/} {\bf 2023} 008}

\bibitem{Shirke-2024}
Shirke S, Pradhan B~K, Chatterjee D, Sagunski L and Schaffner-Bielich J 2024 Effects of dark matter on {$f$}-mode oscillations of neutron stars \href{https://doi.org/10.1103/PhysRevD.110.063025}{{\em Phys. Rev. D\/} {\bf 110} 063025}

\bibitem{Husain-2025}
Husain W 2026 F-mode oscillations of neutron stars with dark matter from neutron decay: Implications for gravitational-wave detectability \href{https://doi.org/10.1016/j.dark.2025.102208}{{\em Phys. Dark Univ.\/} {\bf 51} 102208}

\bibitem{Harris-2025}
Harris S~P and Horowitz C~J 2026 Bulk viscosity from neutron decays to dark baryons in neutron star matter \href{https://doi.org/10.1103/m1ct-vtgc}{{\em Phys. Rev. D\/} {\bf 113} 103033}

\bibitem{Antoniadis-2013}
Antoniadis J, Freire P~C~C, Wex N {\em et~al.\/} 2013 A massive pulsar in a compact relativistic binary \href{https://doi.org/10.1126/science.1233232}{{\em Science\/} {\bf 340} 1233232}

\bibitem{Cromartie-2020}
Cromartie H~T, Fonseca E, Ransom S~M {\em et~al.\/} 2020 Relativistic {S}hapiro delay measurements of an extremely massive millisecond pulsar \href{https://doi.org/10.1038/s41550-019-0880-2}{{\em Nat. Astron.\/} {\bf 4} 72--76}

\bibitem{Zhou-2023}
Zhou D 2023 Neutron star constraints on neutron dark decays \href{https://doi.org/10.3390/universe9110484}{{\em Universe\/} {\bf 9} 484}

\bibitem{Gardner-2023}
Gardner S and Zakeri M 2024 Probing dark sectors with neutron stars \href{https://doi.org/10.3390/universe10020067}{{\em Universe\/} {\bf 10} 67}

\bibitem{Bramante-2024}
Bramante J and Raj N 2024 Dark matter in compact stars \href{https://doi.org/10.1016/j.physrep.2023.12.001}{{\em Phys. Rep.\/} {\bf 1052} 1--48}

\bibitem{Grippa-2025}
Grippa F, Lambiase G and Poddar T~K 2025 Searching for new physics in an ultradense environment: A review on dark matter admixed neutron stars \href{https://doi.org/10.3390/universe11030074}{{\em Universe\/} {\bf 11} 74}

\bibitem{HESS-2023}
Doroshenko V, Suleimanov V, Pühlhofer G and Santangelo A 2022 A strangely light neutron star within a supernova remnant \href{https://doi.org/10.1038/s41550-022-01800-1}{{\em Nat. Astron.\/} {\bf 6} 1444–1451}

\bibitem{Mauviard_2025}
Mauviard L, Guillot S, Salmi T {\em et~al.\/} 2025 A {NICER} view of the 1.4~{$M_\odot$} edge-on pulsar {PSR J0614$-$3329} \href{https://doi.org/10.3847/1538-4357/ae145d}{{\em Astrophys. J.\/} {\bf 995} 60}

\bibitem{Choudhury_2024}
Choudhury D, Salmi T, Vinciguerra S {\em et~al.\/} 2024 A {NICER} view of the nearest and brightest millisecond pulsar: {PSR} {J0437–4715} \href{https://doi.org/10.3847/2041-8213/ad5a6f}{{\em Astrophys. J. Lett.\/} {\bf 971} L20}

\bibitem{Salmi-2024}
Salmi T, Deneva J~S, Ray P~S {\em et~al.\/} 2024 A {NICER} view of {PSR J1231$-$1411}: a complex case \href{https://doi.org/10.3847/1538-4357/ad81d2}{{\em Astrophys. J.\/} {\bf 976} 58}

\bibitem{Baglio-2013}
Baglio M~C, D'Avanzo P, Mu{\~n}oz-Darias T, Breton R~P and Campana S 2013 The long-term evolution of the {X}-ray pulsar {XTE J1814$-$338}: a receding jet contribution to the quiescent optical emission? \href{https://doi.org/10.1051/0004-6361/201322442}{{\em Astron. Astrophys.\/} {\bf 559} A42}

\bibitem{Kini-2024}
Kini Y, Salmi T, Vinciguerra S {\em et~al.\/} 2024 Constraining the properties of the thermonuclear burst oscillation source {XTE J1814$-$338} through pulse profile modelling \href{https://doi.org/10.1093/mnras/stae2398}{{\em Mon. Not. R. Astron. Soc.\/} {\bf 535} 1507--1525}

\bibitem{Kubis-2023}
Kubis S, W{\'o}jcik W, Castillo D~A and Zabari N 2023 Relativistic mean-field model for the ultracompact low-mass neutron star {HESS} {J1731-347} \href{https://doi.org/10.1103/PhysRevC.108.045803}{{\em Phys. Rev. C\/} {\bf 108} 045803}

\bibitem{Gao-2024}
Gao B, Yan Y and Harada M 2024 Reconciling constraints from the supernova remnant {HESS} {J1731-347} with the parity doublet model \href{https://doi.org/10.1103/PhysRevC.109.065807}{{\em Phys. Rev. C\/} {\bf 109} 065807}

\bibitem{Veselsky-2025a}
Veselský M, Koliogiannis P, Petousis V, Leja J and Moustakidis C 2025 How the {HESS J1731$-$347} object could be explained using {$K^-$} condensation \href{https://doi.org/10.1016/j.physletb.2024.139185}{{\em Phys. Lett. B\/} {\bf 860} 139185}

\bibitem{Veselsky-2025b}
Veselsk{\'y} M, Petousis V, Koliogiannis P~S, Moustakidis C~C and Leja J 2025 Simultaneous explanation of {XTE J1814$-$338} and {HESS J1731$-$347} objects using {$K^-$} and {$\bar{K}^0$} condensates \href{https://doi.org/10.1103/PhysRevD.111.L061308}{{\em Phys. Rev. D\/} {\bf 111} L061308}

\bibitem{Li-2023}
Li J~J and Sedrakian A 2023 Baryonic models of ultra-low-mass compact stars for the central compact object in {HESS} {J1731-347} \href{https://doi.org/10.1016/j.physletb.2023.138062}{{\em Phys. Lett. B\/} {\bf 844} 138062}

\bibitem{Brodie-2023}
Brodie L and Haber A 2023 Nuclear and hybrid equations of state in light of the low-mass compact star in {HESS} {J1731-347} \href{https://doi.org/10.1103/PhysRevC.108.025806}{{\em Phys. Rev. C\/} {\bf 108} 025806}

\bibitem{Sedrakian-2023}
Li J~J, Sedrakian A and Alford M 2023 Ultracompact hybrid stars consistent with multimessenger astrophysics \href{https://doi.org/10.1103/PhysRevD.107.023018}{{\em Phys. Rev. D\/} {\bf 107} 023018}

\bibitem{Mariani-2024}
Mariani M, Ranea-Sandoval I~F, Lugones G and Orsaria M~G 2024 Could a slow stable hybrid star explain the central compact object in {HESS} {J1731-347?} \href{https://doi.org/10.1103/PhysRevD.110.043026}{{\em Phys. Rev. D\/} {\bf 110} 043026}

\bibitem{Li-2024}
Li J~J, Sedrakian A and Alford M 2024 Hybrid star models in the light of new multimessenger data \href{https://doi.org/10.3847/1538-4357/ad4295}{{\em Astrophys. J.\/} {\bf 967} 116}

\bibitem{Laskos-2024}
Laskos-Patkos P and Moustakidis C~C 2025 {XTE} {J1814-338:} a potential hybrid star candidate \href{https://doi.org/10.1103/PhysRevD.111.063058}{{\em Phys. Rev. D\/} {\bf 111} 063058}

\bibitem{Pitz-2024}
Pitz S~L and Schaffner-Bielich J 2025 Generating ultracompact neutron stars with bosonic dark matter \href{https://doi.org/10.1103/PhysRevD.111.043050}{{\em Phys. Rev. D\/} {\bf 111} 043050}

\bibitem{Yang-2024}
Yang S~H, Pi C~M and Weber F 2025 Strange stars admixed with mirror dark matter: Confronting observations of {XTE} {J1814-338} \href{https://doi.org/10.1103/PhysRevD.111.043037}{{\em Phys. Rev. D\/} {\bf 111} 043037}

\bibitem{Sagun-2023}
Sagun V, Giangrandi E, Dietrich T, Ivanytskyi O, Negreiros R and Providência C 2023 What is the nature of the {HESS} {J1731-347} compact object? \href{https://doi.org/10.3847/1538-4357/acfc9e}{{\em Astrophys. J.\/} {\bf 958} 49}

\bibitem{Lopes-2024}
Lopes L~L and Issifu A 2025 {XTE} {J1814-338} as a dark matter admixed neutron star \href{https://doi.org/10.1016/j.dark.2025.101922}{{\em Phys. Dark Univ.\/} {\bf 48} 101922}

\bibitem{Thakur-2025}
Thakur P, Malik T, Das A, Jha T~K, Sharma B~K and Provid{\^e}ncia C 2025 Feasibility study of a dark matter admixed neutron star based on recent observational constraints \href{https://doi.org/10.1051/0004-6361/202451879}{{\em Astron. Astrophys.\/} {\bf 697} A220}

\bibitem{doi:10.1126/science.1123430}
Hessels J~W~T, Ransom S~M, Stairs I~H, Freire P~C~C, Kaspi V~M and Camilo F 2006 A radio pulsar spinning at 716 {Hz} \href{https://doi.org/10.1126/science.1123430}{{\em Science\/} {\bf 311} 1901--1904}

\bibitem{Akmal-1998}
Akmal A, Pandharipande V~R and Ravenhall D~G 1998 Equation of state of nucleon matter and neutron star structure \href{https://doi.org/10.1103/PhysRevC.58.1804}{{\em Phys. Rev. C\/} {\bf 58} 1804--1828}

\bibitem{Nelson-2019}
Nelson A~E, Reddy S and Zhou D 2019 Dark halos around neutron stars and gravitational waves \href{https://doi.org/10.1088/1475-7516/2019/07/012}{{\em J. Cosmol. Astropart. Phys.\/} {\bf 2019} 012}

\bibitem{Burgio-2024}
Liu H~M, Wei J~B, Li Z~H, Burgio G~F, Das H~C and Schulze H~J 2024 Dark matter effects on the properties of neutron stars: Compactness and tidal deformability \href{https://doi.org/10.1103/PhysRevD.110.023024}{{\em Phys. Rev. D\/} {\bf 110} 023024}

\bibitem{Liu-2024b}
Liu H~M, Wei J~B, Li Z~H, Burgio G and Schulze H~J 2023 Dark matter effects on the properties of neutron stars: Optical radii \href{https://doi.org/10.1016/j.dark.2023.101338}{{\em Phys. Dark Univ.\/} {\bf 42} 101338}

\bibitem{Margaritis-2021}
Margaritis C, Koliogiannis P~S, Kanakis-Pegios A and Moustakidis C~C 2021 Crust-core interface and bulk neutron star properties \href{https://doi.org/10.1103/PhysRevC.104.025805}{{\em Phys. Rev. C\/} {\bf 104} 025805}

\bibitem{Feynman-1949}
Feynman R~P, Metropolis N and Teller E 1949 Equations of state of elements based on the generalized {Fermi-Thomas} theory \href{https://doi.org/10.1103/PhysRev.75.1561}{{\em Phys. Rev.\/} {\bf 75} 1561--1573}

\bibitem{Baym-1971}
{Baym} G, {Pethick} C and {Sutherland} P 1971 The ground state of matter at high densities: equation of state and stellar models \href{https://doi.org/10.1086/151216}{{\em Astrophys. J.\/} {\bf 170} 299}

\bibitem{Cronin-2023}
Cronin J, Zhang X and Kain B 2023 Rotating dark matter admixed neutron stars \href{https://doi.org/10.1103/PhysRevD.108.103016}{{\em Phys. Rev. D\/} {\bf 108} 103016}

\bibitem{Konstantinou-2024}
Konstantinou A 2024 The effect of a dark matter core on the structure of a rotating neutron star \href{https://doi.org/10.3847/1538-4357/ad4701}{{\em Astrophys. J.\/} {\bf 968} 83}

\bibitem{Komatsu-1989}
Komatsu H, Eriguchi Y and Hachisu I 1989 Rapidly rotating general relativistic stars -- {I}. {Numerical} method and its application to uniformly rotating polytropes \href{https://doi.org/10.1093/mnras/237.2.355}{{\em Mon. Not. R. Astron. Soc.\/} {\bf 237} 355--379}

\bibitem{Cook-1994}
{Cook} G~B, {Shapiro} S~L and {Teukolsky} S~A 1994 Rapidly rotating polytropes in general relativity \href{https://doi.org/10.1086/173721}{{\em Astrophys. J.\/} {\bf 422} 227}

\bibitem{Stergioulas-1995}
{Stergioulas} N and {Friedman} J~L 1995 Comparing models of rapidly rotating relativistic stars constructed by two numerical methods \href{https://doi.org/10.1086/175605}{{\em Astrophys. J.\/} {\bf 444} 306}

\bibitem{Miller_2019}
Miller M~C, Lamb F~K, Dittmann A~J {\em et~al.\/} 2019 {PSR} {J0030+0451} mass and radius from {NICER} data and implications for the properties of neutron star matter \href{https://doi.org/10.3847/2041-8213/ab50c5}{{\em Astrophys. J. Lett.\/} {\bf 887} L24}

\bibitem{Riley_2019}
Riley T~E, Watts A~L, Bogdanov S {\em et~al.\/} 2019 A {NICER} view of {PSR} {J0030+0451:} millisecond pulsar parameter estimation \href{https://doi.org/10.3847/2041-8213/ab481c}{{\em Astrophys. J. Lett.\/} {\bf 887} L21}

\bibitem{Raaijmakers_2019}
Raaijmakers G, Riley T~E, Watts A~L {\em et~al.\/} 2019 A {NICER} view of {PSR} {J0030+0451:} implications for the dense matter equation of state \href{https://doi.org/10.3847/2041-8213/ab451a}{{\em Astrophys. J. Lett.\/} {\bf 887} L22}

\bibitem{Miller_2021}
Miller M~C, Lamb F~K, Dittmann A~J {\em et~al.\/} 2021 The radius of {PSR} {J0740+6620} from {NICER} and {XMM-Newton} data \href{https://doi.org/10.3847/2041-8213/ac089b}{{\em Astrophys. J. Lett.\/} {\bf 918} L28}

\bibitem{Riley_2021}
Riley T~E, Watts A~L, Ray P~S {\em et~al.\/} 2021 A {NICER} view of the massive pulsar {PSR} {J0740+6620} informed by radio timing and {XMM-Newton} spectroscopy \href{https://doi.org/10.3847/2041-8213/ac0a81}{{\em Astrophys. J. Lett.\/} {\bf 918} L27}

\bibitem{Dittmann_2024}
Dittmann A~J, Miller M~C, Lamb F~K {\em et~al.\/} 2024 A more precise measurement of the radius of {PSR} {J0740+6620} using updated {NICER} data \href{https://doi.org/10.3847/1538-4357/ad5f1e}{{\em Astrophys. J.\/} {\bf 974} 295}

\bibitem{PhysRevLett.119.161101}
Abbott B~P, Abbott R, Abbott T~D {\em et~al.\/} (LIGO Scientific Collaboration and Virgo Collaboration) 2017 {GW170817:} observation of gravitational waves from a binary neutron star inspiral \href{https://doi.org/10.1103/PhysRevLett.119.161101}{{\em Phys. Rev. Lett.\/} {\bf 119} 161101}

\bibitem{Abbott_2018}
Abbott B~P, Abbott R, Abbott T~D {\em et~al.\/} (The LIGO Scientific Collaboration and the Virgo Collaboration) 2018 {GW170817}: Measurements of neutron star radii and equation of state \href{https://doi.org/10.1103/PhysRevLett.121.161101}{{\em Phys. Rev. Lett.\/} {\bf 121} 161101}

\bibitem{Abbott-2019-X}
Abbott B~P, Abbott R, Abbott T~D {\em et~al.\/} (LIGO Scientific Collaboration and Virgo Collaboration) 2019 Properties of the binary neutron star merger {GW170817} \href{https://doi.org/10.1103/PhysRevX.9.011001}{{\em Phys. Rev. X\/} {\bf 9} 011001}

\bibitem{Miller_2026}
Miller M~C, Dittmann A~J, Holt I~M {\em et~al.\/} 2026 The radius of {PSR} {J0437–4715} from {NICER} data \href{https://doi.org/10.3847/2041-8213/ae5057}{{\em Astrophys. J. Lett.\/} {\bf 1000} L48}

\bibitem{Vinciguerra_2024}
Vinciguerra S, Salmi T, Watts A~L {\em et~al.\/} 2024 An updated mass--radius analysis of the 2017–2018 {NICER} data set of {PSR} {J0030+0451} \href{https://doi.org/10.3847/1538-4357/acfb83}{{\em Astrophys. J.\/} {\bf 961} 62}

\bibitem{Martinez-2015}
Martinez J~G, Stovall K, Freire P~C~C, Deneva J~S, Jenet F~A, McLaughlin M~A, Bagchi M, Bates S~D and Ridolfi A 2015 Pulsar {J0453+1559}: A double neutron star system with a large mass asymmetry \href{https://doi.org/10.1088/0004-637X/812/2/143}{{\em Astrophys. J.\/} {\bf 812} 143}

\bibitem{Abbott-2020-GW190814}
Abbott R, Abbott T~D, Abraham S {\em et~al.\/} 2020 {GW190814}: Gravitational waves from the coalescence of a 23 solar mass black hole with a 2.6 solar mass compact object \href{https://doi.org/10.3847/2041-8213/ab960f}{{\em Astrophys. J. Lett.\/} {\bf 896} L44}

\bibitem{Abac-2024-GW230529}
Abac A~G, Abbott R, Abouelfettouh I {\em et~al.\/} 2024 Observation of gravitational waves from the coalescence of a 2.5--4.5~{$M_\odot$} compact object and a neutron star \href{https://doi.org/10.3847/2041-8213/ad5beb}{{\em Astrophys. J. Lett.\/} {\bf 970} L34}

\bibitem{LVK-2026-GWTC6}
{LIGO Scientific Collaboration}, {Virgo Collaboration} and {KAGRA Collaboration} 2026 {GWTC-6.0}: Observations up to the end of the fourth {LIGO-Virgo-KAGRA} observing run \href{https://doi.org/10.48550/arXiv.2612.23563}{{\em arXiv\/}  2612.23563}

\bibitem{LVK-2026-GWTC6-pop}
{LIGO Scientific Collaboration}, {Virgo Collaboration} and {KAGRA Collaboration} 2026 {GWTC-6.0}: Population properties of merging compact binaries \href{https://doi.org/10.48550/arXiv.2612.23189}{{\em arXiv\/}  2612.23189}

\end{thebibliography}

\end{document}